\documentclass[longauth]{aa}  

\usepackage{graphicx}
\usepackage{txfonts}
\usepackage{hyperref}
\usepackage{booktabs}
\usepackage{orcidlink}
\usepackage{multirow}
\usepackage{tabularray}
\usepackage{float}
\usepackage{afterpage}
\usepackage{placeins}
\usepackage{siunitx}
\usepackage[normalem]{ulem}

\begin{document}

   \title{Characterising turbulent HII regions with pulsar dispersion measure variations and scintillation}

\author{F.~Iraci\orcidlink{0009-0001-0068-4727}\inst{\ref{APC},\ref{inaf-oac}}\fnmsep\thanks{\email{firaci@apc.in2p3.fr}}
          \and
          S.~K.~Ocker\orcidlink{0000-0002-4941-5333}\inst{\ref{carnegie},\ref{caltech}}\fnmsep\thanks{\email{socker@caltech.edu}}
          \and
          J.~P.~W.~Verbiest\orcidlink{0000-0002-4088-896X}\inst{\ref{fsi}}
          \and
          C.~Tiburzi\orcidlink{0000-0001-66-51-4811}\inst{\ref{inaf-oabrera}}
          \and
          A.~Possenti\orcidlink{0000-0001-5902-3731}\inst{\ref{inaf-oac}}
          \and
          A.~Chalumeau\orcidlink{0000-0003-2111-1001}\inst{\ref{LPC2E}}
          \and
          B.~Ciardi\orcidlink{}\inst{\ref{maxplanck-garching}}
          \and
          J.M.~Grie{\ss}meier\orcidlink{0000-0003-3362-7996}\inst{\ref{LPC2E},\ref{ORN}}
          \and
          J.~K\"unsem\"oller\orcidlink{}\inst{\ref{uni-bielefeld}}
          \and
          M.~Serylak\orcidlink{0000-0002-6670-652X}\inst{\ref{SKA JB}}
          \and
          C.Vocks\orcidlink{0000-0001-8583-8619}\inst{\ref{Leibniz inst AIP}}
          \and
          J.~Wang\orcidlink{0000-0003-1933-6498}\inst{\ref{Bokum AIRUB}}
        }
    \institute{Université Paris Cité, CNRS, Astroparticule et Cosmologie, F-75013 Paris, France\label{APC}
    \and
   INAF - Osservatorio Astronomico di Cagliari, via della Scienza 5, 09047 Selargius (CA), Italy\label{inaf-oac}
   \and
   Observatories of the Carnegie Institution for Science, Pasadena, CA 91101, USA\label{carnegie}
   \and
   Cahill Center for Astronomy and Astrophysics, California Institute of Technology, Pasadena, CA 91125, USA\label{caltech}
   \and
    Florida Space Institute, University of Central Florida, 12354 Research Parkway, Orlando, FL 32826, USA\label{fsi}
    \and
    INAF - Osservatorio Astronomico di Brera, via E. Bianchi 46, I-23807 Merate, Italy\label{inaf-oabrera}
    \and
    LPC2E, OSUC, Univ Orleans, CNRS, CNES, Observatoire de Paris, F-45071 Orleans, France\label{LPC2E}
    \and
    Max Planck Institute for Astrophysics, Karl-Schwarzschild-Str. 1, 85741 Garching, Germany\label{maxplanck-garching}
    \and
    ORN, Observatoire de Paris, Universit\'{e} PSL, Univ Orl\'{e}ans, CNRS, 18330 Nan\c{c}ay, France\label{ORN}
    \and
    Fakult\"at f\"ur Physik, Universit\"at Bielefeld, Postfach 100131, 33501 Bielefeld, Germany\label{uni-bielefeld}
    \and
    SKA Observatory, Jodrell Bank, Lower Withington, Macclesfield, Cheshire, SK11 9FT, UK\label{SKA JB}
    \and
    Leibniz-Institut f\"ur Astrophysik Potsdam (AIP), 14482 Potsdam, Germany\label{Leibniz inst AIP}
    \and
    Ruhr-Universit\"at Bochum, Fakult\"at f\"ur Physik und Astronomie, Astronomisches Institut (AIRUB), 44801 Bochum, Germany\label{Bokum AIRUB}
    }
   \date{Received XX; accepted XX}

   \abstract
   {Radio pulsars are exceptional probes of the ionised interstellar medium: their signals accumulate a delay proportional to the electron density distribution along the line of sight (LoS) as they propagate through the intervening plasma.
   Recent cross-matching of the known pulsar population against HII region catalogues has revealed over 600 LoSs intersecting such highly ionised structures \citep{Ocker2024ApJ}, opening the possibility of characterising their turbulent properties through pulsar observations.}
   {We test whether the dispersion measure (DM) variations and refractive interstellar scintillation (RISS) are consistent with being dominated by foreground HII regions, and characterise the electron density fluctuations along the pulsars' LoS.}
   {We crossmatched 153 LOFAR-monitored pulsars against HII region catalogues, identifying PSRs~J0358+5413, J0407+1607, and J2225+6535 as suitable targets. 
   From a $\sim$10-year dataset covering 100--200~MHz, we computed DM structure functions to estimate the density fluctuation strength $C_n^2$ and spectral index $\beta$.
   RISS timescales are measured from flux-density variations to derive the diffractive scintillation timescale $\hat{\Delta t}_d$ under the single thin-screen hypothesis. 
   Results are compared to an independent sample of pulsars with no catalogued HII regions along their LoSs.}
   {The DM structure function spectral indices are shallower than that expected for Kolmogorov-like turbulence, but still consistent within~$\sim 2\sigma$.
   The $C_n^2$ values for PSRs~J0358+5413 and J2225+6535 are significantly higher than values inferred for pulsars that do not lie behind HII regions.
   The large uncertainties on PSR~J0407+1607 parameters prevent firm conclusions for this pulsar.
   For two of the three pulsars (J0358+5413 and J0407+1607), the power-law measured from the DM structure function, anchored at $\hat{\Delta t_d}$, does not match the large DM lags. 
   PSR~J2225+6535 is the exception, where the extrapolation is mildly-consistent within such a large range of spatial scales.
   Finally, for PSR~J0358+5413, the only pulsar in our sample with independent scintillation measurements at higher frequencies, the derived $\hat{\Delta t}_d$ is consistent with those previous studies. 
   }
   {We show that pulsar LoSs intersecting HII regions tend to exibhit enhanced density fluctuations and that these can be probed through DM analysis.
   Future scintillation and scattering campaigns at higher frequencies will be essential to characterise these structures and their contributions to the overall turbulence.
   }

   \titlerunning{}
   \authorrunning{F.~Iraci \& S.~K.~Ocker et al}
   \maketitle

\section{Introduction}\label{sec:intro}

Radio pulsars are highly sensitive tools for the study of the ionized interstellar medium (IISM). Plasma propagation effects are routinely observed towards radio pulsars and manifest as dispersion and scattering-induced time delays and intensity modulations. The dispersion measure (${\rm DM} = \int n_e dl$) encodes the mean electron density ($n_e$) along the pulsar line-of-sight (LoS), while scintillation on minutes-to-months  timescales traces electron density fluctuations that arise from a combination of underlying turbulent and discrete structures across a vast range of spatial scales.

HII regions are clouds of interstellar gas in which hydrogen is almost fully ionised by the ultraviolet radiation of nearby hot, massive O and B stars \citep{Osterbrock2006}. Their enhanced free-electron density can make them significant contributors to the DM and scattering of pulsars seen through them: as much as a third of the known pulsar population lies behind an HII region \citep{Ocker2024ApJ}, and these regions may dominate the DM and scattering of pulsars located deep in the Galactic plane \citep{spangler91,mckee97,Ocker2024ApJ}. However, pulsar observations generally yield path-integrated measures of the plasma along the LoS, and it is often difficult to disentangle the DM and scattering contributions of HII regions from those of the broader ISM. In the few cases where both the pulsar and HII region distances are known, pulsar observations have been used to infer the mean electron density and magnetic field strength of HII regions \citep{harveysmith2011,ocker2020}, and hint at density fluctuations that are enhanced in HII regions relative to the diffuse ISM \citep{ocker2020,mall2022,ocker2024_scintarcs}. Accurate characterization of HII regions' contributions to DM and scattering is vital to the next generation of Galactic electron density models, the accuracy of which is increasingly limited by their inclusion of only small numbers of discrete ISM structures \citep{Ocker2026ApJ}.

In this work, we evaluate another potential probe of HII regions' internal structure: pulsar DM variations. Electron density fluctuations along pulsar LoSs, combined with pulsars' often substantial proper motions, result in DM variations over days to months. Pulsar DM variations show a wide range of trends \citep{Lam2016ApJ}, including systematic increases and decreases due to the pulsar's radial motion through the ISM \citep{jones2017,Donner2020A&A}, annual periodic modulations due to the LoS passing through the solar corona \citep{madison19,Tiburzi2021A&A}, and stochastic variations consistent with a turbulent power-law spectrum of density fluctuations \citep{you2007}. Occasionally, discrete changes in DM are observed and attributed to small ($\sim$au) scale plasma structures or gradients in the ISM \citep{Keith2013MNRAS,coles2015, Wu2023MNRAS}. However, the specific impact of HII regions on pulsar DM variations has remained largely unconstrained.

This work follows up on \cite{Ocker2024ApJ} by exploiting the Low-Frequency Array (LOFAR), which provides high sensitivity to propagation effects and enables measurement of high-precision DM time series. We have identified six pulsars monitored by LOFAR that likely lie behind HII regions, three of which have DMs routinely monitored with high precision. In this paper, we analyze the DM variations and refractive scintillation of these pulsars to infer the strength of turbulent density fluctuations along their LoSs, and we assess whether the observed propagation effects are consistent with being dominated by the foreground HII regions. Section~\ref{sec:data} describes the observations used in this work. Methods used to identify the foreground HII regions and to measure and interpret the DM time series are described in Section~\ref{sec:methods}, along with a description of complementary constraints on refractive scintillation. The analysis and results are presented in Section~\ref{sec: res&analysis}, and the discussion in Section~\ref{sec:discussion}.

\section{Data}\label{sec:data}

For this work, we used data collected by LOFAR \citep{vanHaarlem2013A&A}, a European low-frequency radio interferometer consisting of a large number of modules (hereafter referred to as stations) distributed across Europe. 
The 24 stations located around Exloo, in the Netherlands, form the so-called Core, while additional stations are spread elsewhere in the Netherlands (the remote stations) and across the continent (the international stations).
In this work, we made use of data from the Core and from six stations located in Germany: DE601, DE602, DE603, DE604, DE605, and DE609 \citep{Kondratiev2016A&A, Bilous2016A&A, Donner2020A&A, DonnerJ_thesis_2022}.
LOFAR has an ongoing monitoring program for pulsar observations carried out since 2012, with around 153 pulsar regularly monitored.
The observations were carried out using the High-Band Antennas (HBA), which operate in the frequency range 100-200~MHz with a central frequency of 153.8~MHz. 
The folded data have a frequency resolution of 195~kHz per channel and a 10~s sub-integration length. 
These archives are then averaged in time to 60~s sub-integrations and, for the analysis in this work, averaged in 10 channels each.
Reducing the number of frequency channels increases the signal-to-noise ratio per channel and reduces the data volume.


\section{Methods}\label{sec:methods}

In this section, we describe the methods used to characterise the ISM along the lines of sight to our target pulsars.
We begin with a cross-match of the LOFAR pulsar sample against catalogued HII regions to identify potential alignments (Section~\ref{subsec:hii crossmatch}), followed by the timing procedure used to extract dispersion measure time series (Section~\ref{subsec:timing}).
We then describe the analysis of the DM time series (Section~\ref{subsec: DM time series}), from which we derive structure functions (Section~\ref{subsec:structure function}) and density fluctuation spectra (Section~\ref{subsec:density fluctuations spec}).
Finally, we present our refractive interstellar scintillation analysis (Section~\ref{subsec:refractive}).

\subsection{HII regions crossmatch}\label{subsec:hii crossmatch}

The validation of a crossmatch between a pulsar line of sight (LoS) and an HII region follows the procedure described in \cite{Ocker2024ApJ}, from which we also adopt the HII region catalogues: WISE \citep{Anderson2014ApJS} and HH14 \citep{HouHan2014A&A}.
The WISE catalogue provides centroid positions and angular sizes of HII regions derived from infrared and radio observations, while HH14 compiles spectral line measurements from optical and radio detections in the literature and contains only the centroid information. 
For HII regions in HH14 we therefore assume a physical radius of 10~pc, which is a reasonable approximation given that the majority of WISE HII regions have radii of 10~pc or less.
Because the full extent of the ionised gas included in HII regions is not well constrained, we validate a crossmatch for any LoS lying within twice the angular radius of the HII region (for WISE) or within a 20~pc impact parameter (for HH14).
While \cite{Ocker2024ApJ} applied this procedure to the full pulsar catalogue, here we restrict the analysis to 153 pulsars monitored with LOFAR.

Out of the whole LOFAR catalogue, we found six pulsars with a positive crossmatch with the HH14 catalogue (no crossmatches were found with WISE): PSRs~J0358+5413, J0407+1607, J0609+2130, J0614+2229, J1955+2908, and J2225+6535.
Among these, we excluded from the analysis PSRs~J0609+2130, J0614+2229, J1955+2908 because of their low S/N in LOFAR observations.
We then examined archival infrared and H$\alpha$ images of the HII regions and removed spurious crossmatches.
Table~\ref{tab:LOFAR HII crossmatch} lists relevant properties of the pulsars and foreground HII regions.
\begin{table*}[ht!]
\centering
\caption{LOFAR pulsars and the corresponding HII region along their LoS. For each pulsar we report the Galactic coordinates, the distance and the transverse velocity. Pulsars marked with $^{\dag}$ have their distance and transverse velocity derived from the parallax and proper motion of \citet{Chatterjee2004ApJ} (PSR~J0358+5413) and \citet{Deller2019ApJ} (PSR~J2225+6535).
For PSR~J0407+1607, marked with $^*$, the distance is derived from the electron density model NE2025 \citep{Ocker2026ApJ} with a fractional uncertainty set to $20\%$ and its transverse velocity is derived from LOFAR timing (see Section~\ref{subsec:timing} and Table~\ref{tab:timing_J0407}).
For the HII regions part of the table reports galactic coordinates, distance, and the impact parameter of the pulsar LoS with respect to the HII region centroid.}
\label{tab:LOFAR HII crossmatch}
\small

\begin{tabular}{l c c c c c c c c}
\toprule
\multicolumn{5}{c}{\textbf{Pulsar}} & \multicolumn{4}{c}{\textbf{HII}} \\
\cmidrule(lr){1-5}\cmidrule(lr){6-9}
\textbf{Name} &
$l$ [deg] &
$b$ [deg] &
$d_{psr}$ [kpc] &
$v_{\perp}$ [km/s] &
$l$ [deg] &
$b$ [deg] &
$d_{\mathrm{HII}}$ [kpc] &
$r_{\rm imp}$ [pc] \\
\midrule
J0358+5413$^{\dag}$ &
148.19 & 0.81 & $1.10\pm0.2$ & $64^{+14}_{-9}$ &
148.540 & $-$0.240 & $0.850\pm0.150$ & 16.4 \\
\midrule
J0407+1607$^*$ &
176.62 & $-$25.66 & $2.2\pm0.4$ & $175^{+61}_{-52}$ &
176.24 & $-$20.88 & $0.15\pm0.05$ & 12.5 \\
\midrule
J2225+6535\textsuperscript{\dag} &
108.6 & 6.8 & $0.8^{+0.2}_{-0.1}$ & $763^{+138}_{-100}$ &
107.92 & 5.78 & $0.76\pm0.03$ & 17.1 \\
& & & & &
108.86 & 6.15 & $0.76\pm0.03$ & 9.7 \\
\bottomrule
\end{tabular}
\end{table*}

\begin{table}[h]
    \centering
    \caption{Dispersion measure derived in this work, at a central frequency of 153.8 MHz. 
    DM is referred to the reference epoch DMEPOCH. 
    For PSR~J0407+1607 we additionally report the proper motion components in right ascension and declination, PMRA and PMDEC, derived from the timing analysis.}
    \label{tab:timing_J0407}
    \begin{tabular}{ll}
        \toprule
        \multicolumn{2}{c}{PSR J0358+5413} \\
        \midrule
        Data span (MJD)                 & 56542 -- 60200 \\
        DMEPOCH (MJD)                   & 49616 \\
        DM (pc cm$^{-3}$)               & 57.13851(4) \\
        \addlinespace
        \midrule
        \multicolumn{2}{c}{PSR J0407+1607} \\
        \midrule
        Data span (MJD)                 & 56531 -- 60234 \\
        DMEPOCH (MJD)                   & 52799 \\
        DM (pc cm$^{-3}$)               & $35.61199(3)$ \\
        PMRA (mas yr$^{-1}$)            & $-8 \pm 1$ \\
        PMDEC (mas yr$^{-1}$)           & $15 \pm 5$ \\
        \addlinespace
        \midrule
        \multicolumn{2}{c}{PSR J2225+6535} \\
        \midrule
        Data span (MJD)                 & 56525 -- 60228 \\
        DMEPOCH (MJD)                   & 54420 \\
        DM (pc cm$^{-3}$)               & 36.56(2) \\
        \bottomrule
    \end{tabular}
\end{table}

\subsection{Timing}\label{subsec:timing}

To generate pulse times-of-arrival (ToAs) from LOFAR observations, we follow the procedure outlined in \citet{Donner2020A&A, Tiburzi2021A&A, Iraci2025A&A}, using the tools of the \textsc{PSRCHIVE} software package to  construct a frequency-resolved template profile with high signal-to-noise ratio (S/N) by summing multiple observations together.
Having a channelised template allows us to account for profile evolution, which is particularly relevant at low frequencies and could otherwise mimic frequency-dependent propagation effects.
We then computed the ToAs by cross-correlating each frequency channel of an individual observation with the corresponding channel of the template \citep{Taylor1992RSPTA}.
This procedure yields one ToA per frequency channel for each observation \citep{Donner2020A&A, Tiburzi2021A&A}.
Finally, outlier rejection is performed using a Huber regression-based algorithm, following \citet{Tiburzi2019MNRAS}.

In Table~\ref{tab:timing_J0407} we report the DM parameters obtained for the three pulsars and, since no proper motion for PSR~J0407+1607 is available in the literature, we derived it from our LOFAR timing data. 
The relatively large uncertainty on the proper motion parameters reflects the limited timing precision achievable at low frequencies (central frequency $153.8$~MHz).

\subsection{Dispersion measure time series}\label{subsec: DM time series}
The low observing frequencies of LOFAR maximise pulsar timing sensitivity to DM variations, enabling us to track interstellar density fluctuations with high precision over a multi-year baseline. 
To obtain DM measurements over time, we adopt the epoch-wise (EW) method described in \citet{Iraci2024A&A}, in which a DM value is inferred for each individual observation using the pulsar timing software \textsc{Tempo2} \citep{Hobbs2006MNRAS}, resulting in DM time series spanning more than 10 years of LOFAR observations\footnote{Scattering variations could bias the DM recovery; however, none of the pulsars included in this analysis shows evidence of scattering variations.}. 
Since DM variations induced by interstellar turbulence are expected to follow a red-noise process, we complement the EW time series with a spectral analysis of the timing residuals.
We used the \textsc{libstempo} timing package \citep{libstempo2020} together with the \textsc{Enterprise} software \citep{Ellis2020zndo}, sampling the posterior with \textsc{PTMCMCSampler} \citep{PTMCMC2017}. 
To model DM variations we adopted a free-spectrum model \citep{Lentati2013PhRvD, Chalumeau2022MNRAS, Iraci2025A&A}, in which the power at each Fourier frequency is sampled independently.
The highest-frequency component retained corresponds to $80/T_\mathrm{span}$ for all pulsars, where $T_{\rm span}$ is the total timespan of the observations, thus acting as a low-pass filter that suppresses short-timescale variability and focuses the analysis on the long-term, low-frequency structures of the DM time series. 
The free-spectrum posterior provides not only the recovered spectrum of the DM variations but also a means to generate synthetic realisations of the process: from the posterior samples we draw an ensemble of DM time series, each sharing the same power spectrum as the data but with independent Fourier phases. These realisations are used in Section~\ref{subsec:structure function} to estimate the uncertainty on the structure function arising from the stochastic nature of the red-noise process.
\subsection{Structure function}\label{subsec:structure function}

We characterise variability in the DM time series using the structure function, which quantifies how the signal varies across different timescales and is defined as the mean squared difference between data points separated by a given time lag $\tau$,
\begin{equation}\label{SF_DM}
    D_\mathrm{DM}(\tau) = \langle \left[ \mathrm{DM}(t+\tau) - \mathrm{DM}(t) \right]^2 \rangle \,.
\end{equation}
Structure function analysis is particularly effective for identifying red noise: long-term, time-correlated variations manifest as a characteristic rise in the structure function at large lags. 
This is because the structure function measures the mean squared difference between pairs of points separated by a given lag, and for a red process this difference grows with lag, as widely separated points become progressively less correlated.

The structure function is also closely connected to the power spectral density (PSD) of the analysed quantity \citep[][Appendix~B]{Keith2013MNRAS}. 
For a stochastic process such as $\mathrm{DM}(t)$ whose PSD is assumed to follow a power law $P(f) \propto f^{-\gamma}$, with $f$ the Fourier frequency and $\gamma$ the spectral index, the structure function scales as
\begin{equation}
    D_\mathrm{DM}(\tau) \propto \tau^{\gamma - 1}\,.
\end{equation}
For turbulence with a wavenumber spectrum of electron-density fluctuations $P_{3\mathrm{D}}(q) \propto q^{-\beta}$, projection along the line of sight and the conversion of spatial scales into temporal lags through the transverse motion relate the temporal and spatial indices as $\gamma = \beta - 1$ \citep[]{Rickett1990ARA&A}. 
For Kolmogorov-like turbulence, $\beta = 11/3$, giving $\gamma = \beta - 1 = 8/3$ and thus 
\begin{equation}
    D_\mathrm{DM}(\tau) \propto \tau^{5/3}\,.
\end{equation}
In practice the structure function is modelled as a white noise plus power-law process,
\begin{equation}\label{eq:SF_fit}
    D_{\mathrm{DM}}(\tau) = \mathrm{WN} + A\,\tau^{\gamma-1}\,,
\end{equation}
where $\mathrm{WN}$ is a constant offset and $A$ is a normalisation constant. 
The white noise term accounts for the finite measurement uncertainty of the per-epoch DM estimates: since these errors are uncorrelated between epochs, they contribute a lag-independent offset to the structure function, which dominates at short lags and produces the characteristic plateau observed. 
The power-law term instead captures the expected turbulent red-noise process, which dominates at long lags. 
Modelling the two contributions jointly prevents the white-noise plateau from biasing the recovered spectral index.



\subsection{Density fluctuation spectrum}\label{subsec:density fluctuations spec}

While the DM structure function provides a direct description of the variability observed in the pulsar data, our ultimate goal is to infer the properties of the underlying electron density fluctuations, which likely trace a combination of turbulence and discrete structures. 
In the standard picture of IISM turbulence, density inhomogeneities are described by a spatial wavenumber spectrum,
\begin{equation}\label{eq:P_delta_n_e}
    P_{\delta n_e}(q) = C_n^2\,q^{-\beta},
\end{equation}
where $q$ is the spatial wavenumber, $C_n^2$ sets the amplitude of the density fluctuations, and $\beta$ is the spectral index.
This is the same spectral index $\beta$ introduced in Section~\ref{subsec:structure function}: the power-law slope of the DM structure function directly constrains it through the relation $\gamma=\beta-1$ derived there, so that measuring the temporal structure of $DM(t)$ provides a measurement of the spatial spectrum of the electron-density fluctuations.
In a turbulent cascade, this power law holds over the range $2\pi/l_o \ll q \ll 2\pi/l_i$, bounded by the outer scale $l_o$ (where energy is injected) and the inner scale $l_i$ (where energy dissipates).

Temporal DM variations arise as the LoS samples different regions of turbulent plasma through the relative motion between the observer, the pulsar, and the intervening medium. 
The DM structure function can thus be directly related to the amplitude of the density fluctuation spectrum; following \citet{Lam2016ApJ} and \citet{Ocker2021ApJ}, this amplitude can be estimated as
\begin{equation}\label{eq:Cn2 (D_DM)}
    \hat{C}_n^2(\tau) = \frac{1}{K_{\rm DM}(\beta)} \left[ \frac{D_{\rm DM}(\tau)}{d_{\mathrm{psr}}\,(v_{\rm eff,\perp}\,\tau)^{\beta-2}} \right], \qquad q \approx \frac{2\pi}{v_{\rm eff,\perp}\,\tau},
\end{equation}
where $\hat{C}_n^2(\tau)$ is the estimate of $C_n^2$ at lag $\tau$.
Averaging it over lags yields a single estimate per pulsar, which we denote as  $\hat{C}_n^2$ (Sect.~\ref{subsec: Constraints on the Density Fluctuation Spectrum}).
The second relation gives the spatial wavenumber $q$ probed at a given time lag $\tau$: the effective transverse motion translates a temporal lag into a spatial separation $v_{\rm eff,\perp}\,\tau$ across the medium, so that each lag of the structure function samples the density spectrum at the corresponding wavenumber. 
$K_{\rm DM}(\beta)$ is a numerical factor \citep{Lam2016ApJ},
\begin{equation}\label{eq:Kdm}
    K_{\rm DM}(\beta) = \frac{8\pi^2}{(\beta-2)\,2^{\beta-2}} 
    \frac{\Gamma(2-\beta/2)}{\Gamma(\beta/2)},
\end{equation}
with $\Gamma$ the Gamma function. For Kolmogorov-like turbulence, 
$K_{\rm DM}(11/3) \approx 88.3$.

The conversion between time lag $\tau$ and spatial scales (or equivalently, wavenumber $q$) depends upon the transverse velocity of the LoS motion through the ISM, or $v_{\rm eff,\perp}$ in Equation~\ref{eq:Cn2 (D_DM)}. This transverse velocity is \citep{Cordes1998ApJ}
\begin{equation}\label{eq:veff}
    v_{\rm eff,\perp} = (1-s)\,v_{\rm psr,\perp} + s\,v_{\oplus,\perp} - v_{m,\perp},
\end{equation}
where $v_{\rm psr,\perp}$, $v_{\oplus,\perp}$, and $v_{m,\perp}$ are the transverse velocities of the pulsar, Earth, and ISM relative to the LoS, respectively, and $s$ is the fractional distance to the ISM region of interest.
Here we implicitly assume the thin-screen approximation and that the turbulent plasma responsible for the observed DM variations is associated with the foreground HII region at a distance $d_{\rm HII}$. 
The fractional screen distance is then defined as
\begin{equation}\label{eq:fractional_distance}
    s = \frac{d_{\rm psr} - d_{\rm HII}}{d_{\rm psr}}\,.
\end{equation}
We propagate the uncertainties on $d_{\rm psr}$ and $d_{\rm HII}$ to $s$ and to all derived quantities via Monte Carlo sampling, retaining only realisations with $d_{\rm HII} < d_{\rm psr}$ (i.e. $s > 0$), consistent with the assumption of a foreground screen (see Table~\ref{tab:refractive timescale}).
Given the distance uncertainties, the HII region lies in front of the pulsar with a probability of 87\% for PSR~J0358+5413, 71\% for PSR~J2225+6535, and $\sim$100\% for PSR~J0407+1607.
Throughout this work we neglect the transverse motion of the ISM, setting $v_{m,\perp} \approx 0$, as its peculiar velocity is expected to be small compared to the combined transverse motion of the pulsar and the Earth \citep{Frail1990AJ, Reid2019ApJ}.
In principle, the DM structure function can also be expressed as an integral over multiple regions of distinct $C_{n}^2$, located at different fractional distances $s$ and hence having different $v_{\rm eff,\perp}$ \citep{Lam2016ApJ}. 
However, in practice we do not know a priori how many distinct ISM regions exist along any given pulsar LoS.
For the pulsars considered in this work, we at least know of existing HII regions at independently determined distances along each LoS, and so we proceed by testing the hypothesis that the HII regions dominate the observed DM variations, using the formalism above.


\subsection{Refractive interstellar scintillation}\label{subsec:refractive}

Scintillation offers a complementary way to probe the turbulent nature of the IISM.
As the pulsar signal propagates through electron-density fluctuations, part of the radio waves are deflected and reach the observer along multiple paths.
The interference between these paths produces scintillation, observed as a modulation of the signal intensity in time and frequency \citep{Rickett1990ARA&A}. 
Two principal regimes are distinguished: \textit{diffractive interstellar scintillation} (DISS), arising from small-scale electron-density fluctuations, produces narrowband, short-timescale intensity variations \citep{Gupta1994MNRAS, Bhat1999ApJS}; 
\textit{refractive interstellar scintillation} (RISS), caused by larger-scale inhomogeneities, leads to broader-band, slower modulations on timescales of days to months \citep{Rickett1977ARA&A, Rickett1986ApJ, Cordes1986ApJ, Coles1987ApJ}. In this work we empirically measure RISS, since at the low frequencies probed by LOFAR the diffractive scintillation pattern becomes extremely fine in both time and frequency and is therefore difficult to resolve.
However, for one of our pulsars, J0358$+$5413, DISS has been extensively observed at higher radio frequencies \citep{xu2018,Wang2018A&A,ocker2024_scintarcs}, and we assert that DISS likely occurs for the other two pulsars in our sample given ubiquitous evidence for DISS accompanying RISS along many pulsar LoSs \citep{Rickett1990ARA&A}.

Pulsar observations at low radio frequencies occur in the strong scattering regime, in which the phase fluctuations imposed on the wavefront by the turbulent ISM exceed one radian over the Fresnel scale, so that the wave reaches the observer along multiple, mutually interfering paths. 
The Fresnel scale $r_F$ is the transverse scale over which the geometric propagation delay changes by one radian; it sets the reference scale that separates the diffractive and refractive regimes and statistically connects them. 
Following \citet{Rickett1990ARA&A}, we define the diffractive scale $l_d$ as the transverse separation over which the scattered wave phase changes by one radian, while the refractive scale $l_r$ characterises larger transverse separations where the cumulative effect of phase gradients produces the slower modulations of RISS.

By definition, in the strong scattering regime $l_d \ll r_F \ll l_r$, and these physical scales satisfy
\begin{equation}\label{eq:Fresnel and l_d l_r}
    r_F^2 = l_d\, l_r\,,
\end{equation}
while the Fresnel scale is set by the geometry and the observing wavelength,
\begin{equation}
    r_F^2 = \frac{\lambda\, d_{\mathrm{eff}}}{2\pi}\,, \qquad d_{\mathrm{eff}} = \frac{d_{\mathrm{psr}-\mathrm{screen}}\,d_{\mathrm{screen}}}{d_{\mathrm{psr}}}\,,
\end{equation}
where $\lambda$ is the observing wavelength, $d_{\mathrm{psr}-\mathrm{screen}}$ the pulsar-screen distance, $d_{\mathrm{screen}}$ the screen-observer distance, and $d_{\mathrm{psr}}$ the pulsar distance. 
Using the fractional screen distance $s$ of Equation~\eqref{eq:fractional_distance}, this becomes
\begin{equation}\label{eq:r_F geometry}
    r_F^2 = \frac{\lambda\, d_{\mathrm{psr}}}{2\pi}\, s(1-s),
\end{equation}
where we have used $d_\mathrm{eff} = d_{\mathrm{psr}}\,s(1-s)$.

The diffractive and refractive scintillation timescales are related to the transverse scales via the effective transverse velocity $v_{\mathrm{eff}}$ of the pulsar-Earth-screen system,
\begin{equation}
    \Delta t_d = \frac{l_d}{v_{\mathrm{eff},\perp}}, \qquad \Delta t_r = \frac{l_r}{v_{\mathrm{eff},\perp}},
\end{equation}
so that from Equation~\eqref{eq:Fresnel and l_d l_r} and \eqref{eq:r_F geometry} we can estimate the diffractive scintillation timescale as:
\begin{equation}\label{eq:t_d t_r s relation}
    \hat{\Delta t_d} = \frac{1}{\Delta t_r} \frac{\lambda\, d_{\mathrm{psr}}}{2\pi\, v_{\mathrm{eff},\perp}^2}\, s(1-s).
\end{equation}
As for $\hat{C}_n^2$, the hat denotes an inferred quantity: $\hat{\Delta t}_d$ is not measured directly but derived from the measured refractive timescale $\Delta t_r$ and the screen geometry.
We again proceed by assuming the scattering screen is associated with the foreground HII region, such that this relation directly links the observed scintillation timescales to the position of the HII region.
Note that $v_\mathrm{eff}$ here is the same quantity defined in Equation~\eqref{eq:veff}.

We investigate the presence of refractive scintillation using the observed S/N as a proxy for the flux density.
While there is no robust flux calibration available for LOFAR beamformed data (e.g., \citet{Kondratiev2016A&A} describe the necessary steps for flux calibration, concluding that variations of up to 50\% of the flux density may result), our processing pipeline accounts for the variation of the beam gain with elevation via the \textsc{dreamBeam} software package\footnote{\url{https://github.com/2baOrNot2ba/dreamBeam}} \citep{Carozzi2009MNRAS}.
Therefore, as \textsc{dreamBeam} mitigates one of the dominant sources of systematic variability in the measured S/N, we use a normalized version of the S/N itself as a proxy for the pulsar flux density.
In particular, per each individual observing epoch we calculate $\mathrm{S/N}\,/\sqrt{T_{\text{int}}\,B_{\text{eff}}}$ as expected from the radiometer equation, where $T_{\text{int}}$ is the integration time and $B_{\text{eff}}$ the effective bandwidth, which accounts for Radio Frequency Interference excision in each observation.
This normalisation does not explicitly account for other potential sources of sensitivity variation, such as the system temperature or the fraction of malfunctioning antenna tiles within each station \citep{Kondratiev2016A&A}.
Since LOFAR observations are scheduled at transit and since the local time of transit itself shifts throughout the year, any residual daily-varying effect can only appear as annual periodicity, not at other timescales. As any such periodicity is confined to these fixed timescales, we do not expect these effects to systematically bias the recovered timescale $\Delta t_r$, though they may reduce our sensitivity to it.

Hence, from the normalised S/N time series we compute the autocorrelation function (ACF) \citep{Romani1986mnras} as a function of time lag $\tau$, and fit its central part with a Lorentzian profile,
\begin{equation}\label{eq:lorentzian fit}
    \mathrm{ACF}(\tau) = \frac{A}{\Delta t_r^2 + \tau^2},
\end{equation}
where $A$ is the amplitude and $\Delta t_r$ the characteristic decay timescale. 
The Lorentzian provides a good empirical description of the ACF core and a robust estimate of the decorrelation timescale $\Delta t_r$\footnote{See also \citealt{Daszuta2013MNRAS} for an alternative approach using the flux density structure function.}. 
The fit is performed over lags up to the first zero crossing of the ACF, excluding the zero-lag region, which is dominated by measurement noise rather than intrinsic signal correlations. 
The resulting $\Delta t_r$ is taken as the refractive scintillation timescale.

We then infer $\hat{\Delta t_d}$ by combining the measured $\Delta t_r$ with the fractional screen distance $s$ through Equation~\eqref{eq:t_d t_r s relation}, under the assumption that scintillation along the LoS is dominated by the foreground HII region.
This is a working hypothesis: since the diffuse ISM also contributes to scattering, attributing the observed scintillation entirely to the HII region provides an upper bound on its contribution and allows us to test the consistency of the single-screen picture across the independent DM and scintillation analyses.

Since the phase perturbation induced by interstellar plasma is $\phi = -(r_e/\nu)\,\mathrm{DM}$, where $r_e$ is the classical electron radius and $\nu$ the observing frequency, the phase structure function is related to the DM structure function by
\begin{equation}
    D_{\phi}(\tau) = \left(\frac{r_e}{\nu}\right)^2 D_{\mathrm{DM}}(\tau).
\end{equation}
By definition, $D_{\phi}(\Delta t_d) \equiv 1$, which anchors the DM structure function at $D_{\mathrm{DM}}(\Delta t_d) = (\nu/r_e)^{2}$ \citep{Cordes1998ApJ, Lam2016ApJ}, corresponding to spatial scales of $\sim 10^3$~km. 
Hence, the inferred $\hat{\Delta t_d}$ provides a fixed point on the DM structure function, directly linking the scintillation and turbulence analyses under the single-screen hypothesis.


\section{Results and analysis}\label{sec: res&analysis}

\begin{figure*}
    \centering
    \includegraphics[width=\textwidth]{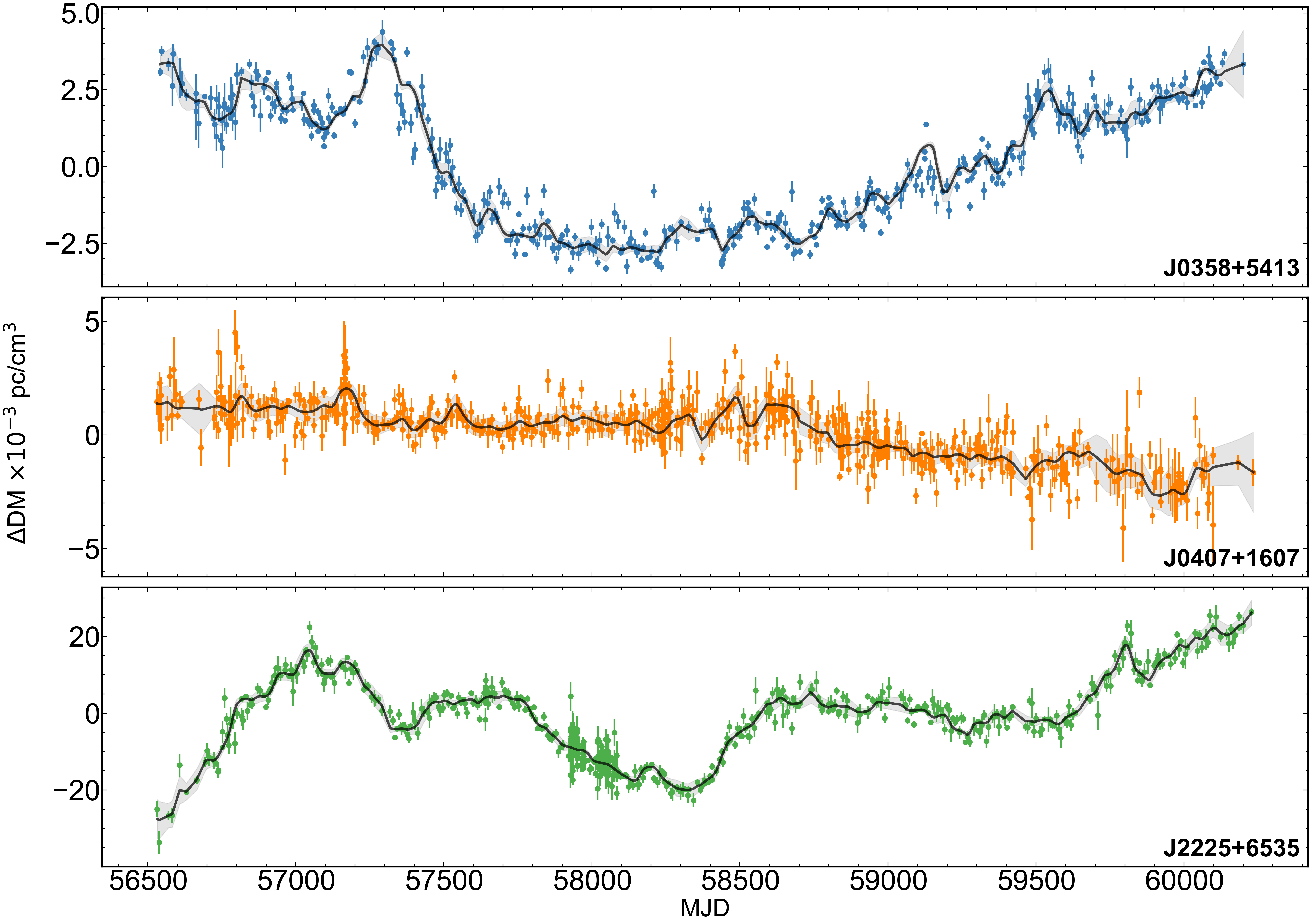}
    \caption{DM time series for PSRs~J0358+5413 (top), J0407+1607 (middle), and J2225+6535 (bottom), derived from the epoch-wise method (dots).
    The solid black lines show the smoothed time series; shaded regions indicate the corresponding $1\sigma$ uncertainty.
    The values displayed are the difference between the measured and the nominal DM (see Table~\ref{tab:timing_J0407}).}
    \label{fig:DMts}
\end{figure*}

In Figure~\ref{fig:DMts} we present the DM time series of PSRs~J0358+5413, J0407+1607, and J2225+6535. 
As described in Section~\ref{subsec: DM time series}, these were derived using the EW method.
None of the three pulsars exhibit clear deterministic linear trends over the observing span.
Instead, the long term DM variations appear dominated by stochastic fluctuations, likely due to the IISM along the LoS.
In particular, PSRs~J0358+5413 and J2225+6535 display pronounced changes in slope, a characteristic signature of stochastic density fluctuations.
The spikes in the DM time series of PSR~J0407+1607 are due to the solar wind, given its ecliptic latitude of $-4.74^{\circ}$.
For the structure function analysis the solar wind signal has been subtracted from the DM time series using the spherical model of \cite{Edwards2006MNRAS}\footnote{Note that departures from the spherical model associated to the solar cycle have been observed \citep{Tiburzi2019MNRAS, Tiburzi2023AdSpR, Waszewski2025SpWea}, and efforts to improve such model for pulsar timing analysis are ongoing \citep[see e.g.][]{Susarla2024A&A}.}

\begin{figure}
    \centering
    \includegraphics[width=\linewidth]{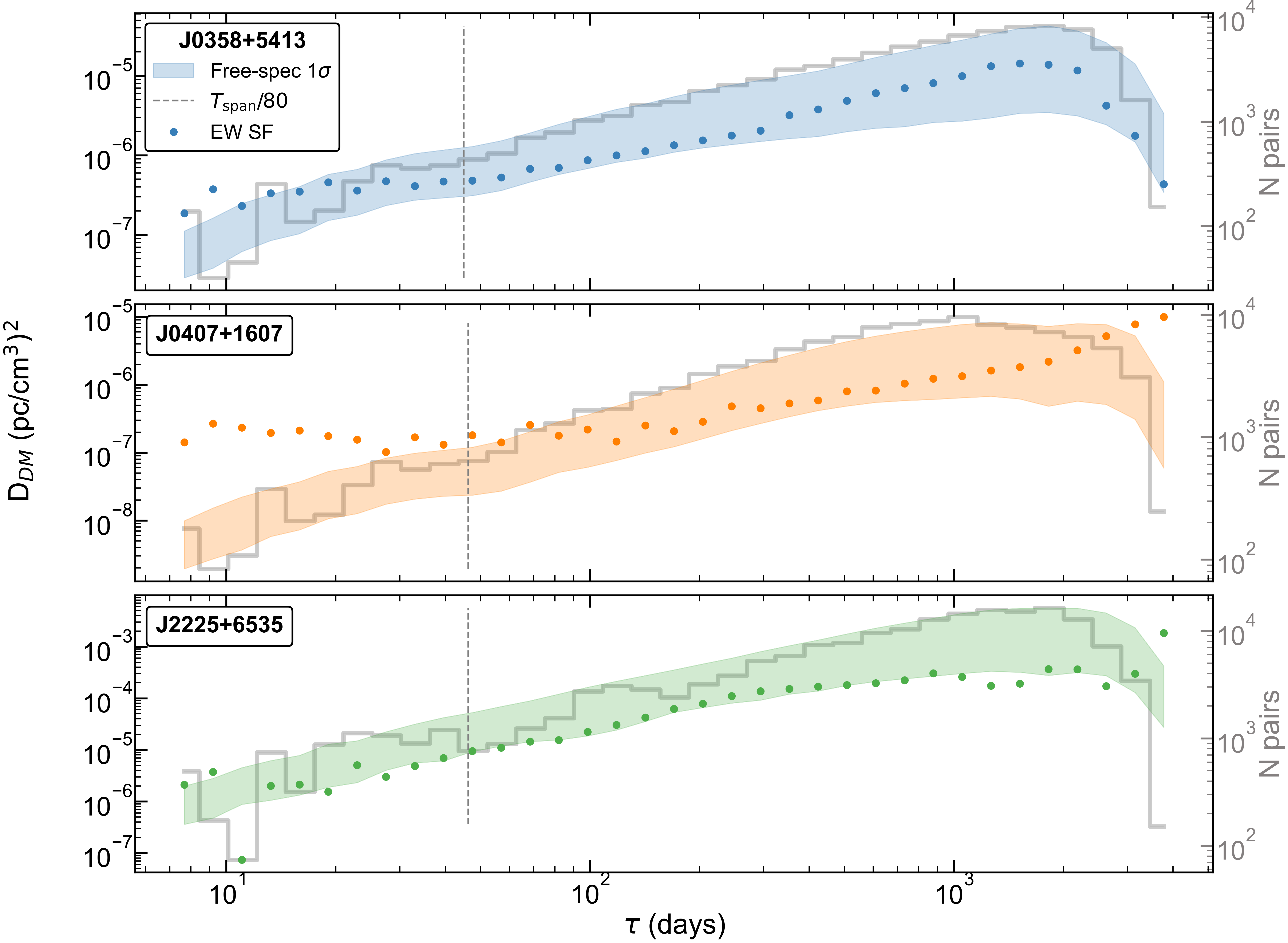}
    \caption{DM structure functions for PSRs~J0358+5413 (top panel), J0407+1607 (middle panel), and J2225+6535 (bottom panel) derived from the EW method (dots). 
    The shaded regions represent the DM structure functions obtained from DM time series simulated via the free-spectrum analysis. 
    The grey histograms in the background show the number of DM pairs per lag bin (right-hand y-axis). 
    The vertical dashed line marks the lag corresponding to the highest Fourier frequency component considered in the free-spectrum analysis.}
    \label{fig:SFs}
\end{figure}

In Figure~\ref{fig:SFs} we present the structure function vs. time lag for each pulsar. 
At short lags, white noise from random DM fluctuations dominates, producing the flat plateau visible in each structure function. 
This effect is particularly pronounced for PSR~J0407+1607, whose DM time series exhibits higher noise levels compared to the other two pulsars.
As the lag increases, the structure functions rise, reflecting the red-noise nature of DM variations: larger time separations correspond to larger expected DM differences.
At the longest lags, however, the structure function values become unreliable due to poor statistics, as the number of pairs that contribute to those estimates decreases.
The shaded regions in Figure~\ref{fig:SFs} represent the uncertainty on the structure function arising from the stochastic nature of the red-noise process.
Because a red process concentrates its power on long timescales, any single realisation of the DM time series, including the observed one, yields a structure function that can deviate significantly from the ensemble average. 
To quantify this scatter, we draw an ensemble of DM time series from the free-spectrum posterior samples (Section~\ref{subsec: DM time series}; the free spectra themselves are shown in Appendix~\ref{Appendix:freespec}), compute the structure function of each realisation, and take the spread across the ensemble as the shaded band.
A measured structure function lying within this band is therefore consistent with being a single stochastic realisation of the inferred red-noise process. 
Since the free-spectrum model acts as a low-pass filter retaining only Fourier components up to $80/T_\mathrm{span}$, short-timescale variability below the corresponding cutoff period $t_\mathrm{cut} = T_\mathrm{span}/80 \approx 45~$days (vertical dashed line) is suppressed. 
As a result, the white-noise contribution that typically dominates at these short lags is absent from the realisations, and the shaded region does not reproduce the flat plateau seen in the measured structure functions at lags~$\lesssim t_{\mathrm{cut}}$.
Each time lag can be converted to a corresponding spatial scale using the effective velocity of each pulsar (reported in Table~\ref{tab:refractive timescale}).
The probed spatial scales span $\sim10^{-2}-10^3$~au for PSR~J0358+5413, $\sim5\times10^{-4}-3\times10^{1}$~au for PSR~J0407+1607, and $\sim10^{-2}-10^3$~au for PSR~J2225+6535. The wide range of scales accessible to each pulsar is primarily set by its effective velocity: a higher velocity maps a given 
temporal baseline onto a larger spatial separation, thereby extending the dynamic range of spatial scales probed. 
Notably, the shaded regions, which reflect the red-noise 
variability captured by the free-spectrum realisations, are therefore representative only of the spatial scales above $\sim t_\mathrm{cut} \, v_{\mathrm{eff},\perp}$, corresponding to the low-pass filter cutoff discussed above.

\subsection{Constraints on the Density Fluctuation Spectrum}\label{subsec: Constraints on the Density Fluctuation Spectrum}
\begin{figure}
    \centering
    \includegraphics[width=\linewidth]{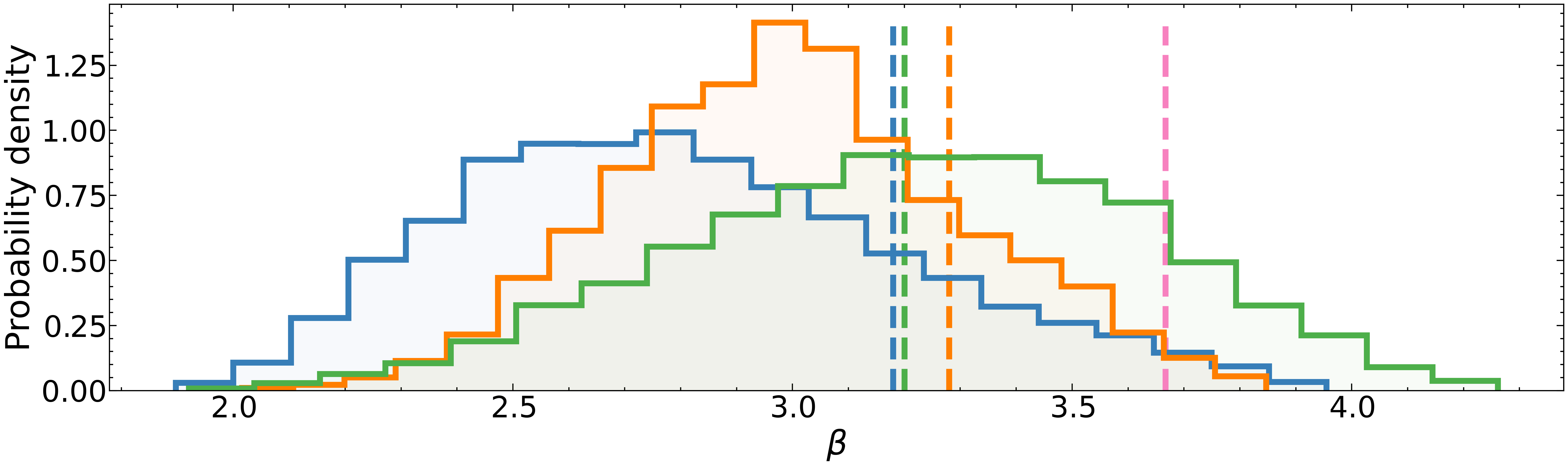}
    \caption{Histograms of $\beta$ values computed from the free-spectra DM structure functions of PSRs~J0358+5413 (blue), J0407+1607 (orange), J2225+6535 (green). 
    Dashed vertical lines represent the $\beta$ value computed from fitting the EW DM time series. 
    The pink dashed vertical line corresponds to the Kolmogorov slope $\beta=11/3$}.
    \label{fig:beta hist}
\end{figure}

To assess the consistency of our measurements with Kolmogorov-like turbulence, we fit the structure functions following Equation~\eqref{eq:SF_fit} (see Table~\ref{tab:beta fit} for the resulting values). 
We exclude the last few lags where the number of pairs decreases by a factor of $2$-$3$. 
For the free-spectrum structure functions, we additionally retain only lags larger than $T_{\mathrm{span}}/80$, corresponding to the highest Fourier frequency component used in the analysis. 
Since this cut acts as a low-pass 
filter, suppressing short-lag white noise contributions, the fit consists only of the power-law term in Equation~\eqref{eq:SF_fit}.
The EW best-fit slopes $\beta$ for all three pulsars are smaller than the Kolmogorov prediction of $\beta = 11/3$.
\begin{table}[]
    \centering
    \caption{Best-fit spectral indices $\beta$ obtained from the EW structure function analysis using the power-law model of Equation~\eqref{eq:SF_fit}. The distribution of $\beta$ obtained from the free-spectrum realisations is shown separately in Figure~\ref{fig:beta hist}.}
    \label{tab:beta fit}
    \begin{tabular}{c|c}
    \toprule
        PSR & $\beta$  \\
    \midrule
        J0358+5413 & $ 3.18 \pm 0.04  $ \\
        J0407+1607 & $ 3.04 \pm 0.07 $ \\
        J2225+6535 & $ 3.2  \pm  0.1 $ \\
    \bottomrule
    \end{tabular}
\end{table}
For each realisation in the free-spectrum ensemble we compute its structure function and fit it with the power-law model, obtaining one value of $\beta$ per realisation. 
The resulting distribution of $\beta$ values reflects the range of slopes compatible with the red-noise uncertainty of each dataset. 
As shown in Figure~\ref{fig:beta hist}, the Kolmogorov value $\beta = 11/3$ falls at the 97.3th, 98.1th, and 85.1th percentile of the distributions for PSRs~J0358+5413, J0407+1607, and J2225+6535, respectively ($1.93\sigma$, $2.07\sigma$, and $1.04\sigma$).
All three pulsars are therefore mildly compatible with Kolmogorov-like turbulence within $\sim2\sigma$, with J2225+6535 showing the best agreement. We also note that any contribution to the structure function from linear trends in DM vs. time would manifest as a quadratic dependence on lag, and would therefore yield inferences of $\beta$ larger than $11/3$ (the opposite of what is seen).
This suggests that, while hints of departure from a Kolmogorov-like turbulent medium are present, longer DM time series will be needed to confirm it. 

For each pulsar, we compute $\hat{C}_n^2(\tau)$ and the corresponding $q$ from Equation~\eqref{eq:Cn2 (D_DM)}.
The value of $\hat{C}_n^2(\tau)$ strongly depends on $\beta$ such that even a small deviation from $\beta=11/3$ changes it by several orders of magnitude.
Since many of the previous studies we compare our results to assumed $\beta=11/3$ when estimating $C_n^2$ (e.g. \citealt{Cordes2003astro, Krishnakumar2015ApJ, Ocker2021ApJ}), we also fix $\beta=11/3$ throughout the subsequent analysis and interpretation.
We then average $\hat{C}_n^2(\tau)$ over the range of lags where the structure function exhibits a clear power-law trend, i.e. where the red-noise process dominates over the white-noise floor, obtaining $\hat{C}_n^2$ for each pulsar.

\begin{figure}
    \centering
    \includegraphics[width=\linewidth]{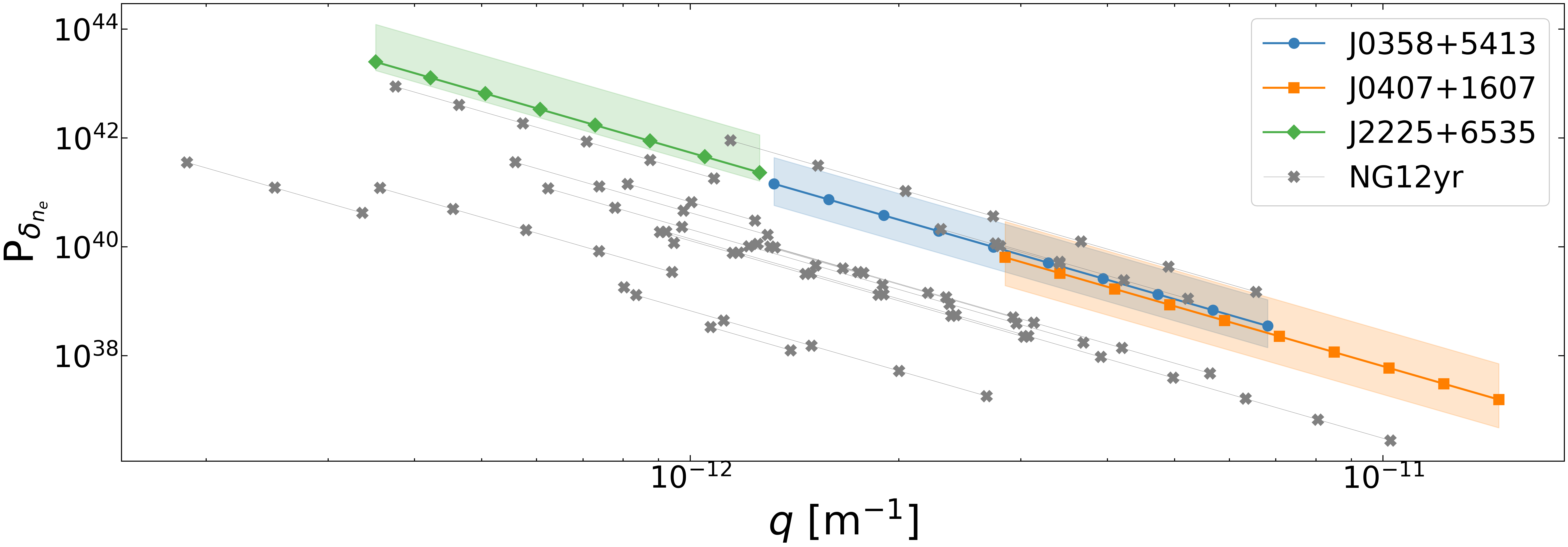}
    \caption{Power spectrum of electron density fluctuations $P_{\delta_{n_e}}$ as a function of spatial wavenumber $q$ for PSRs~J0358+5413, J0407+1607, and J2225+6535 (blue, orange, and green respectively), compared with 18 NANOGrav pulsars from the 12year datasets \citet{Ocker2021ApJ} with no known HII region along their LoS (grey).
    Shaded regions indicate the 68\% confidence interval on $P_{\delta n_e}$ from Monte Carlo error propagation.
    All spectra assume a Kolmogorov slope ($\beta = 11/3$).
    }
    \label{fig:turbulence_spectrum}
\end{figure}

In Figure~\ref{fig:turbulence_spectrum} we show the resulting power spectrum of electron density fluctuations $P_{\delta_{n_e}}$ as a function of spatial wavenumber $q$ for the three target pulsars.
For comparison we include 18 NANOGrav pulsar DM structure functions analysed with the same method by \citet{Ocker2021ApJ}.
None of these pulsars has an HII region along its LoS.
The vertical offset between lines reflects differences in $\hat{C}_n^2$.
The range of $q$ probed by each pulsar differs due to their different effective velocities: PSR~J2225+6535, having the highest $v_\mathrm{eff}$, maps a given time lag onto a larger spatial separation and therefore probes larger spatial scales (smaller wavenumbers $q$) than the other two pulsars.
At comparable wavenumbers, the three target pulsars lie in the upper part of the NANOGrav distribution, with PSR~J2225+6535 standing out clearly above it.
This comparison points to enhanced electron density fluctuations along all three LoSs, possibly associated with the presence of the HII region, with the effect being most prominent for PSR~J2225+6535.

However, the NANOGrav comparison is limited to 18 pulsars.
To quantify this excess more rigorously, in Section~\ref{subsec:control sample} we compare our $\hat{C}_n^2$ estimates with a larger control sample of pulsars without known HII regions along their LoS, for which $\hat{C}_n^2$ is inferred from scattering measurements rather than from DM structure functions.


\subsection{Comparing $C_n^2$ to a control sample}\label{subsec:control sample}

The density fluctuation amplitude $C_{n}^2$ can be inferred in a variety of ways, not only from the DM structure function, but also from scattering measurements. 
Previous studies of pulsar scattering have inferred that $C_{n}^2$ varies by many orders of magnitude between different parts of the Galaxy, with the most pronounced values occurring along LoSs towards the inner Galaxy and along spiral arms \citep[e.g.][]{cordes1991,CordesLazio2002}. Within 3 kpc of the Sun, inferred values of $C_{n}^2$ cluster around $10^{-3.5}$~m$^{-20/3}$, consistent with the expectation for a diffuse Kolmogorov-like medium \citep{Krishnakumar2015ApJ}. 

To place our measurements in this context, we construct control samples from the 171 pulsars with precise distance measurements compiled by \citet[][and refs. therein]{Ocker2026ApJ}, excluding those with a positive HII crossmatch.
For these pulsars, we infer $\hat{C}_n^2$ from published scattering timescales $\tau_{1\mathrm{GHz}}$, as described below\footnote{Only pulsars with $\tau_{1\mathrm{GHz}}$ measurements are used for the $\hat{C}_n^2$ estimate, although we also show those without one for completeness.}. 
We apply two distance criteria.
The first includes all pulsars within 3~kpc and provides a global reference for the diffuse IISM density fluctuation strength.
The second applies a stricter cut of $|\Delta d_{\mathrm{psr}}| \leq 0.5$~kpc around each target pulsar, yielding three separate control samples, one per target, that probe a depth through the IISM comparable to that of our targets.
The spatial distribution of the 3~kpc sample projected onto the sky is shown in Figure~\ref{fig:Halpha_3kpc}; the three $0.5$~kpc samples, that are subsets of it, are shown in Appendix~\ref{Appendix:control_samples}.

Following \citet{CordesLazio2002} and \citet{Krishnakumar2015ApJ}, and assuming a statistically homogeneous Kolmogorov-like medium along the LoS, we compute the scattering measure as
\begin{equation}
    \mathrm{SM} = 2.15\, \nu_{\mathrm{GHz}}^{11/3}\, d_{\mathrm{kpc}}^{-5/6}\, 
    \tau_{d,\mathrm{ms}}^{5/6}\,,
\end{equation}
where $\nu_{\mathrm{GHz}}$ is the observing frequency in GHz, $d_{\mathrm{kpc}}$ is the pulsar distance in kpc, and $\tau_{d,\mathrm{ms}}$ is the scattering timescale in milliseconds. 
The LoS-averaged amplitude of the density fluctuations, which we denote
by $\hat{C}_n^2$ throughout the paper, is then estimated as
\begin{equation}
    \hat{C}_n^2 = \frac{\mathrm{SM}}{d_{\mathrm{psr}}},
\end{equation}
where $d_\mathrm{psr}$ is the pulsar distance in kpc.
Throughout the rest of the paper, $\hat{C}_n^2$ denotes 
\begin{figure}
    \centering
    \includegraphics[width=\linewidth]{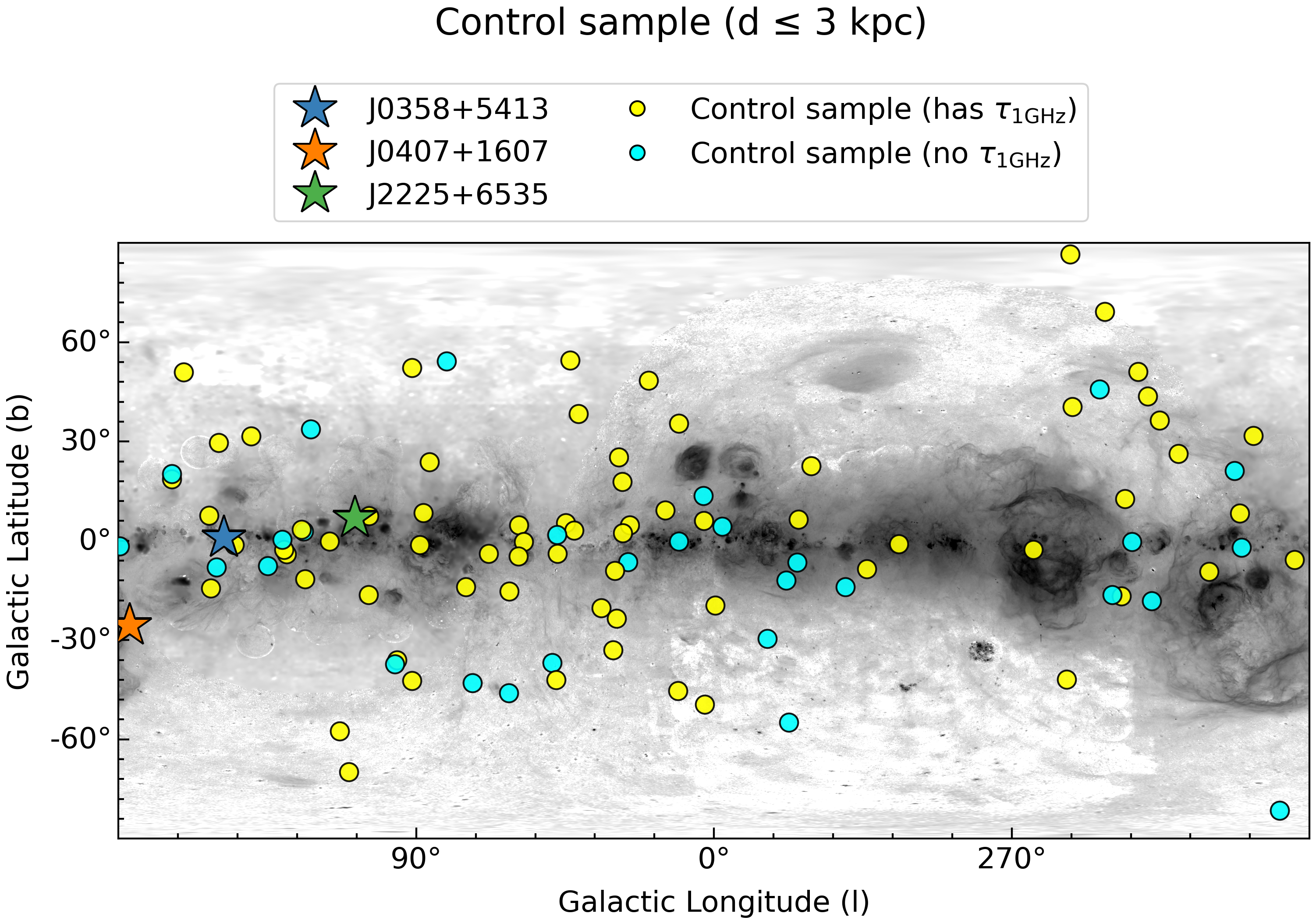}
    \caption{Galactic-coordinate distribution $(l,b)$ of the control sample built from pulsars within $3~\mathrm{kpc}$. 
    Yellow circles mark control pulsars with a measured scattering timescale $\tau_{1\mathrm{GHz}}$, which enter the $\hat{C}_n^2$ estimate; cyan circles mark pulsars without such a measurement, shown for completeness but not used in the analysis. 
    The three stars mark the target pulsars PSR~J0358+5413 (blue), J0407+1607 (orange), and J2225+6535 (green). 
    The background shows the H$\alpha$ map of \citet{Finkbeiner2003ApJ}.}
    \label{fig:Halpha_3kpc}
\end{figure}

\begin{figure}
    \centering
    \includegraphics[width=\linewidth]{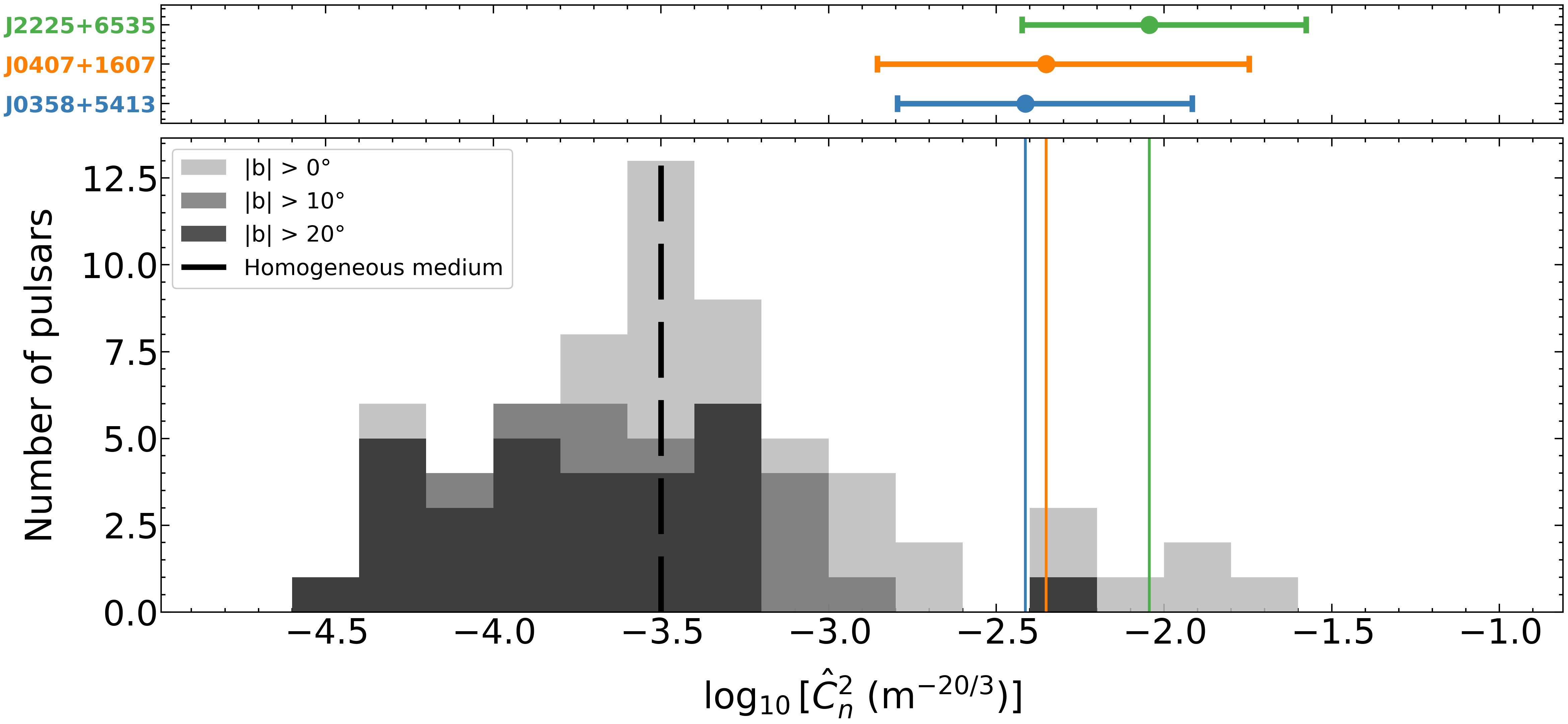}
    \caption{Distribution of $\hat{C}_n^2$ for the control sample of pulsars located within 3\,kpc of the Sun, after excluding pulsars with HII regions along their line of sight and retaining only those with a measured scattering timescale.
    The grey histograms show the control sample for three Galactic latitude cuts, $|b| > 0^\circ$, $>10^\circ$, and $>20^\circ$ (light to dark).
    The black dashed vertical line marks the expected $C_n^2$ for a homogeneous diffuse medium under the Kolmogorov turbulence assumption.
    The top panel shows, for the three target pulsars PSRs~J0358+5413, J0407+1607, and J2225+6535 (blue, orange, and green), the $\hat{C}_n^2$ values inferred from the DM structure function analysis with the corresponding uncertainty obtained from Monte Carlo error propagation.}

    \label{fig:Cn2_3kpc}
\end{figure}

\begin{figure}
    \centering
    \includegraphics[width=\linewidth]{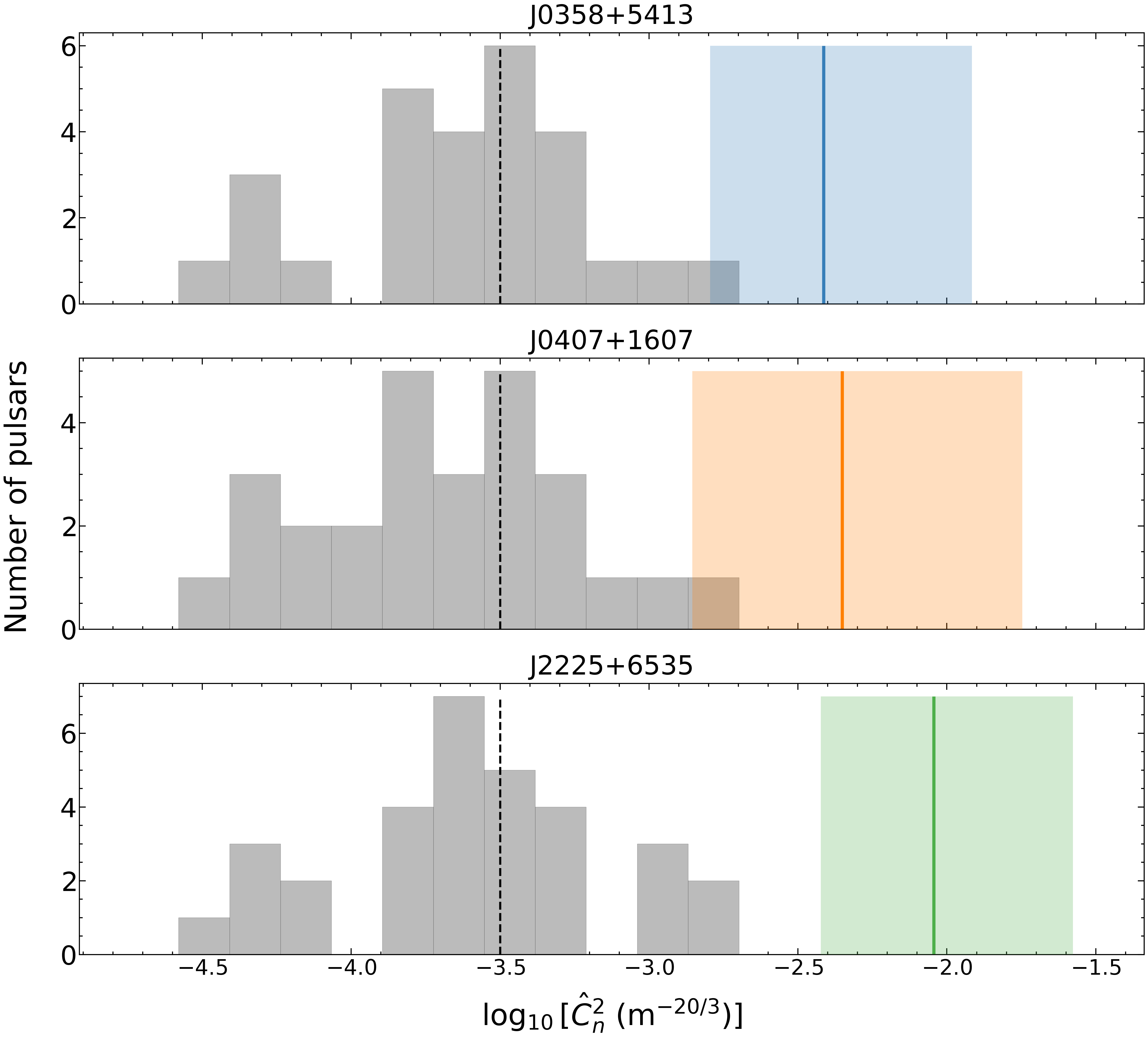}
    \caption{Same as Figure~\ref{fig:Cn2_3kpc}, but for a control sample restricted to pulsars with $\Delta d_{\mathrm{psr}} \leq 0.5$~kpc from the target pulsar, considering all Galactic latitudes. 
    Solid vertical lines indicate the $\hat{C}_n^2$ values inferred from the DM structure function analysis, with shaded regions showing the corresponding uncertainties, in blue, orange, and green for PSRs~J0358+5413, J0407+1607, and J2225+6535, respectively (top, middle, and bottom panel). 
    The dashed vertical line marks the $C_n^2~=~10^{-3.5}~\mathrm{m^{-20/3}}$ expected for a homogeneous diffuse medium under the Kolmogorov turbulence assumption.}
    \label{fig:Cn2_deltaD}
\end{figure}

The resulting $\hat{C}_n^2$ distributions for the two control samples are shown in Figures~\ref{fig:Cn2_3kpc} and~\ref{fig:Cn2_deltaD}, along with the constraints for our three pulsars that likely lie behind HII regions.
When considering the larger control sample within 3 kpc of the Sun, the $\hat{C}_n^2$ values of our three targets fall in the high-$\hat{C}_n^2$ tail of the control distribution, with PSR~J0407+1607 being the closest to the bulk of the population. When the stricter distance cut is applied, all three targets lie well above the control sample distribution, suggesting a clear excess of density fluctuations that cannot be attributed to distance effects alone. Taken together, these results suggest that the presence of an HII region along the LoS is associated with enhanced density fluctuations with respect to the diffuse IISM, consistent with the picture of HII regions acting as localised scattering screens. 
We caution, however, that the sample of pulsars with known HII regions along the LoS remains small, and a larger sample will be necessary to establish this result on firmer statistical grounds.

%
%
\subsection{Comparing refractive scintillation to DM variations}

Throughout the following analysis we work under the hypothesis that the identified HII region acts as the dominant scattering screen responsible for both the observed DM variations and the RISS, which is accompanied by DISS on even smaller scales. 
Under this assumption, the same turbulent medium drives flux-density modulations and DM variations on the timescales sampled by our timing data. 
If the hypothesis holds, the density fluctuations should be described by a single power-law spectrum spanning both diffractive and refractive regimes, and the DM structure function should connect smoothly from diffractive to refractive scales.
We test this hypothesis by comparing the DM structure function measured at large lags with a power-law extrapolation anchored at the diffractive timescale $\hat{\Delta t_d}$ derived from the RISS analysis.

\begin{figure*}
    \centering
    \includegraphics[width=\textwidth]{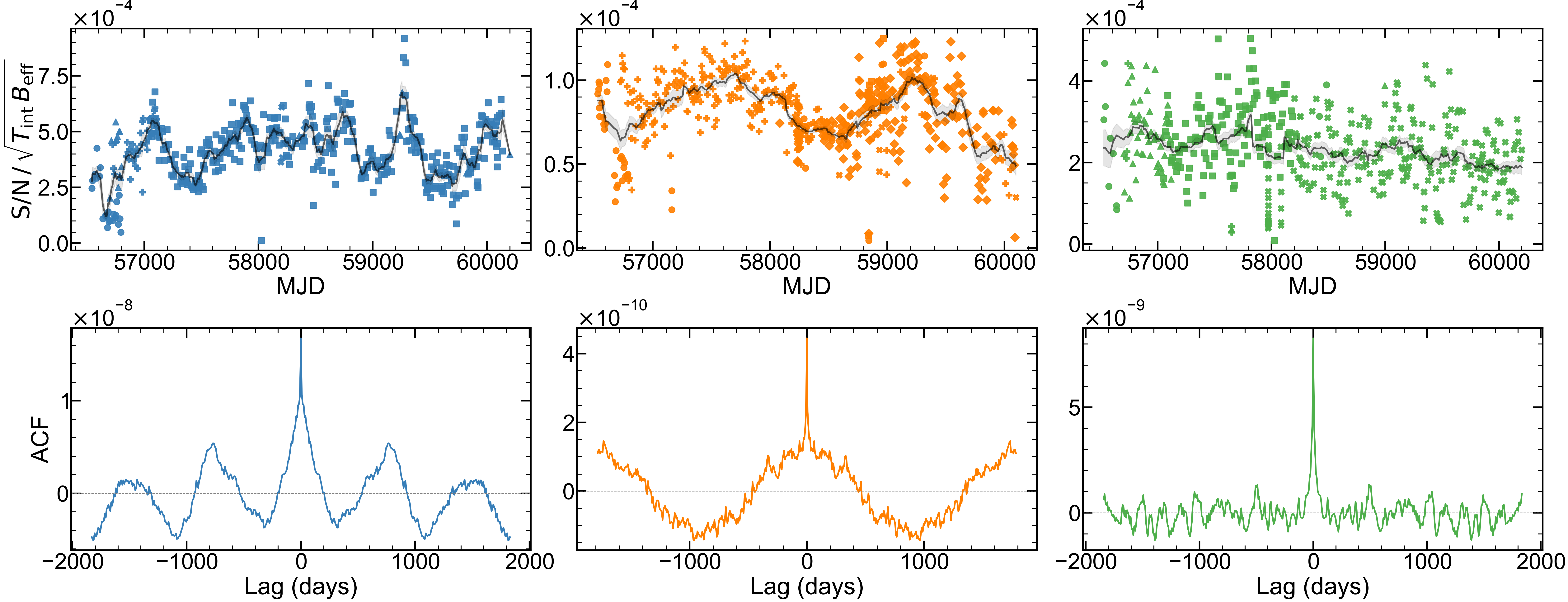}
    \caption{The first row shows the normalised S/N time series, used as a proxy for flux density variations. Circles correspond to DE601 data; squares to DE602; triangles to DE603; diamonds to DE604; plus symbols to DE605; crosses to DE609. 
    The  black lines show the smoothed time series, and the shaded region represent the 1$\sigma$ uncertainty. 
    The second row shows the corresponding ACFs. 
    From left to right, the columns present the results for PSRs~J0358+5413, J0407+1607, and J2225+6535, respectively.}
    \label{fig:ACFs}
\end{figure*}

To this end, we computed refractive scintillation timescales $\Delta t_r$ for each pulsar as outlined in Section~\ref{subsec:refractive}.
Figure~\ref{fig:ACFs} shows the normalised S/N time series and the corresponding ACFs; the resulting timescales are reported in Table~\ref{tab:refractive timescale}. 
For PSRs~J0358+5413 and J0407+1607, clear modulations are visible in the S/N time series, indicative of large-scale electron-density structures along the LoS modulating the measured flux density. 
For PSR~J2225+6535, the time series is instead dominated by white noise, resulting in a larger fractional uncertainty on the measured refractive timescale.

The refractive timescales differ considerably across the three pulsars, consistent with their different effective velocities: a higher $v_{\mathrm{eff,\perp}}$ means the pulsar traverses a given refractive structure in less time, yielding a shorter $\Delta t_r$.
From these timescales we derive the associated refractive spatial scales at the screen position, $l_r = v_{\mathrm{eff,\perp}}\,\Delta t_r$.
We find $l_r = 2.1\pm0.3$~au for PSR~J0358+5413, $l_r = 2.1^{+0.8}_{-0.7}$~au for PSR~J0407+1607, and $l_r = 12\pm2$~au for PSR~J2225+6535. 
All three values are several orders of magnitude smaller than the typical radius of an HII region ($\sim$10~pc), suggesting that these refractive structures would be embedded within the HII region itself.
Moreover, these spatial scales fall within the range probed by the DM variations, providing a direct overlap between the two analyses.

\subsubsection{Testing the single-screen hypothesis via the DM structure function}

\begin{figure*}
    \centering
    \includegraphics[width=\textwidth]{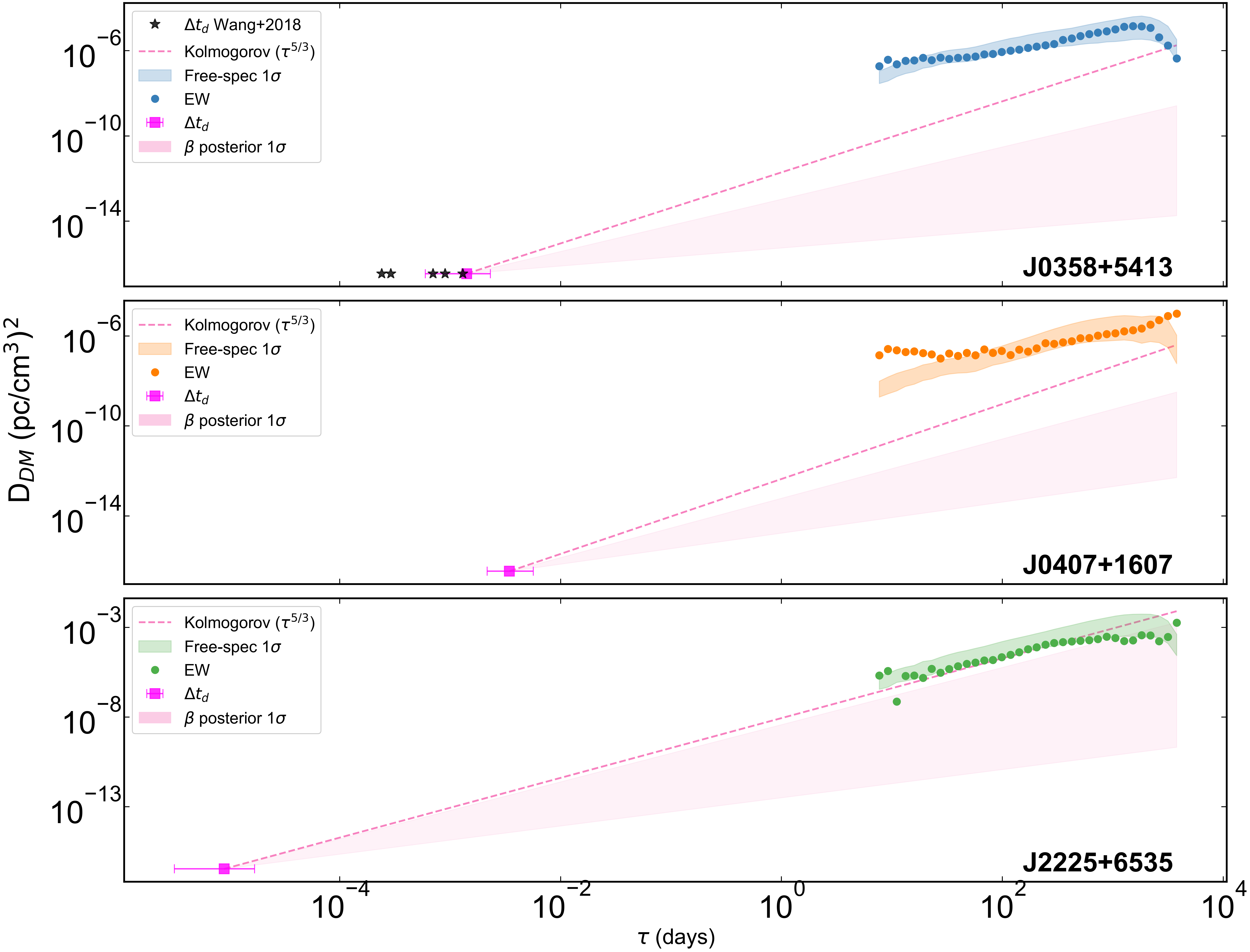}
    \caption{DM structure function $D_{DM}(\tau)$ for PSRs~J0358+5413 (top), J0407+1607 (middle), and J2225+6535 (bottom). 
    Filled circles show the EW structure function, and the shaded region of the corresponding colour indicates the 1$\sigma$ envelope of the free-spectrum realisations.
    The magenta squares mark the derived diffractive timescale $\hat{\Delta t_d}$.
    The dashed line shows the Kolmogorov extrapolation ($D_{DM} \propto \tau^{5/3}$) anchored at $\Delta t_d$, and the light magenta band spans the range of power-law slopes corresponding to the 16th--84th percentile of the $\beta$ distribution inferred from the free-spectrum analysis.
    For PSR~J0358+5413 we show also the diffractive timescales measured by \citet{Wang2018A&A} (black stars) scaled to $153.8$~MHz using the empirical frequency scaling $\Delta t_d \propto \nu^{0.72}$ derived by \citet{Wang2018A&A}.}
    \label{fig:sf_td}
\end{figure*}

The derived diffractive scintillation timescale $\hat{\Delta t_d}$ are reported in the last column of Table~\ref{tab:refractive timescale}.
In Figure~\ref{fig:sf_td} we show the measured DM structure function at large lags together with a power-law extrapolation anchored at $\hat{\Delta t_d}$. 
If the observations are consistent with the hypothesis of a single turbulence cascade from large to small scales, the large-scale $D_{\rm DM}$ should lie within the power-law band extrapolated from $\hat{\Delta t_d}$. 
However, when we adopt the values of $\beta$ inferred from the DM structure function, we find that for all three pulsars the $D_{\mathrm{DM}}$ measured at large lags is inconsistent to $>1\sigma$ with the $\hat{\Delta t_d}$ extrapolation. 
This result suggests that no single power-law spectrum consistent with the DM time series can simultaneously describe the density fluctuations at both diffractive and refractive scales, although we note a possible exception for PSR~J2225$+$6535 below.
This tension may point to a more complex scattering geometry, such as contributions from multiple screens along the LoS, or to a break in the turbulence spectrum between diffractive and refractive regimes. 

Interestingly, despite the $\beta$ values inferred from the DM structure function being in mild tension with Kolmogorov-like turbulence (Figure~\ref{fig:beta hist}), the Kolmogorov extrapolation ($\beta = 11/3$, dashed line) connects $\hat{\Delta t_d}$ to the large-scale $D_{\mathrm{DM}}$ more consistently for PSR~J2225+6535, whereas it falls short for PSRs~J0358+5413 and J0407+1607. 
For PSR~J0358+5413, this comparison is further anchored by the independent diffractive timescale measurements of \citet{Wang2018A&A}, scaled to 153.8~MHz using the empirical frequency scaling $\Delta t_d \propto \nu^{0.72}$ derived by the same authors. 
The agreement between these independently reported values and the $\hat{\Delta t_d}$ we estimate from the observed RISS supports the internal consistency of the single-screen assumption for this pulsar, even if the power-law connection to the large-scale DM structure function remains imperfect.

\begin{table*}[]
    \centering
    \caption{ For each pulsar, the table lists the pulsar name, the fractional distance of the HII region along the line of sight $s$, the effective transverse velocity $v_{\mathrm{eff}}$, the best-fit refractive timescale $\Delta t_r$, and the derived diffractive timescale $\Delta t_d$, computed using Equation~\eqref{eq:t_d t_r s relation}. 
    All scintillation timescales are quoted at the central observing frequency of the LOFAR data ($\nu_c = 153.8$~MHz).
    For PSR~J2225+6535 (marked with~$^*$), $\Delta t_d$ is reported only once, as both HII regions lie at the same distance $d_{{H_{II}}}$, resulting in identical values (see Table~\ref{tab:LOFAR HII crossmatch}).
}
    \label{tab:refractive timescale}
    \begin{tabular}{lccc|c}
    \toprule
        PSR  & s & $v_{\mathrm{eff,\perp}}$ & $\Delta t_r$ & $\hat{\Delta t_d}$\\
             &   & (km/s) &    (days)    &    (sec)    \\
        \midrule
        J0358+5413 & $0.3\pm0.2$ & $52\pm7$ & $73\pm3$ & $120^{+69}_{-76}$   \\
        \midrule
         J0407+1607 & $0.93^{+0.02}_{-0.03}$ & $14\pm5$ & $258 \pm 15$ & $299^{+110}_{-192}$  \\
        \midrule
        J2225+6535$^*$  & $0.1\pm0.1$ & $703\pm25$ & $30 \pm 4$ & $0.8^{+0.5}_{-0.7}$  \\
        \bottomrule
         
    \end{tabular}
\end{table*}

\section{Discussion}\label{sec:discussion}
By assessing the DM time series of three pulsars that likely lie behind HII regions, we have shown that their DM variations are consistent with electron density fluctuations that are strongly enhanced with respect to the diffuse ISM.  
Analysis of the refractive scintillation along these pulsars' LoS yields a slightly more complex picture: the resulting diffractive scintillation timescales that are inferred are too large to be consistent with the DM structure function, and hence point away from the existence of a single power-law spectrum of density fluctuations along the LoS. However, given the small sample size considered here, it remains unclear what conditions are required for an HII region to dominate the scintillation of a given pulsar. Previous study of the distribution of scattering delays for several hundred pulsars found that the majority of those with large scattering lie behind HII regions, but also that the density fluctuation strength must vary significantly between different HII regions to explain the range of scattering observed \citep{Ocker2024ApJ}. 
Here we find a spread of nearly half an order-of-magnitude between the $C_{\rm n}^2$ inferred from just three sightlines. Future work will benefit from assessing how $C_{\rm n}^2$ relates, if at all, to other HII region properties (e.g., size, density, ionizing star type, etc.). 
We continue the discussion below with an assessment of how key assumptions in our analysis impact the results, followed by discussion of each pulsar.

\subsection{Modifying our assumptions}
A key assumption underlying the $\hat{C}_n^2$ estimates presented in Section~\ref{sec: res&analysis} is the location of the scattering screen along the LoS, parametrized by the fractional distance $s$. 
Since the effective transverse velocity depends on $s$ (see Equation~\ref{eq:veff}), and $C_n^2 \propto (v_{\mathrm{eff}}\,\tau)^{-(\beta-2)}$, the inferred density fluctuation amplitude depends directly on where the dominant scattering material is assumed to lie. 
In our fiducial analysis we placed the screen at the distance of the intervening HII region; however it is important to assess how strongly our conclusions rely on it.
To test this assumption, we repeated the full analysis with $s = 0.5$, which corresponds to a screen located midway between the pulsar and the observer.
For PSRs~J0358+5413 and J2225+6535 the inferred $C_n^2$ remains well above the value expected for a homogeneous diffuse medium, and consistent within the uncertainties, regardless of the assumed screen location. 
This indicates that the enhanced density fluctuations along these LoSs are a robust result, not an artifact of the assumed geometry.
For PSR~J0407+1607, instead, the result is strongly sensitive to this assumption: under $s = 0.5$ its $C_n^2$ drops by more than an order of magnitude, becoming consistent with the diffuse medium traced by the control sample. 
We therefore cannot robustly claim enhanced density fluctuations along the LoS of this pulsar.



\subsection{PSR~J0358+5413}

Previous studies of the scintillation of this pulsar have revealed that it exhibits variable scattering from up to four discrete screens, one of which may be inside the HII region Sh 2$-$205 \citep{ocker2024_scintarcs,xu2018,stinebring2007}. This evidence for multiple, potentially varying, scattering locations along the LoS may explain why the diffractive timescale we infer from the observed RISS is inconsistent with the DM structure function. \cite{Wang2018A&A} independently measure the diffractive scintillation timescale at multiple epochs and assess its dependence on radio frequency. Their constraints, shown in Figure~\ref{fig:sf_td}, are consistent with the $\Delta t_d$ we infer from RISS, suggesting that the refractive and diffractive scintillation are attributable to the same scattering medium. However, the $\hat{C}_{\rm n}^2$ inferred by \cite{Wang2018A&A} from scintillation measurements of this pulsar are also broadly consistent with the $\hat{C}_{\rm n}^2$ we infer from the DM structure function, and \cite{Wang2018A&A} infer a scattering screen location consistent with the distance to the HII region. It appears possible that the pulsar's scintillation is dominated by different screens at different times, and the DM variations observed could include contributions from density variations across all of these screens combined. Additional follow-up of this pulsar's scintillation is required to constrain the scattering screen locations more precisely, and could potentially determine the degree of scattering that is attributable to the HII region alone. 
Consistency between the observed scintillation and DM variations can also be tested through phase gradient analysis of the pulsar's dynamic spectrum, which can be used to empirically predict the DM variations as laid out in \cite{reardon2023}.




\subsection{PSR~J0407+1607}

Unlike the other two pulsars discussed here, PSR~J0407+1607 has no previous ISM studies in the literature, making it difficult to place our results in a broader context. 
Furthermore, with a distance of 2.2~kpc, the diffuse electron density integrated over this LoS is substantially larger than for the other two pulsars, likely reducing the contribution of the HII region to the observed DM variations.
Combined with the large uncertainties on the pulsar distance and transverse velocity, both of which propagate directly into the $\hat{C}_n^2$ estimate, we conclude that no robust statement can be made about enhanced density fluctuations for this pulsar.
Complementary studies of DM variations, scattering and scintillation at higher frequencies with other telescopes could help better characterise the turbulent structures probed along this LoS.

\subsection{PSR~J2225+6535}

This pulsar is notable for being one of the few pulsars with an observed H$\alpha$-emitting bow shock \citep{cordes1993}. The shock morphology is directly related to the conditions for ram-pressure balance between the neutron star wind and the ISM, and hence depends on the ISM density \citep{wilkin1996,chatterjee2002}. High-resolution imaging of the bow shock with the Hubble Space Telescope at epochs spaced years apart has revealed evolution of the shock morphology, which can be related to in situ ISM density fluctuations \citep{chatterjee2002,chatterjee2004}. Based on these observations, \cite{Ocker2021ApJ} inferred a $C_{n}^2 = 10^{-0.8\pm0.2}$ m$^{-20/3}$, about a factor of 10 larger than the $\hat{C}_{\rm n}^2$ we infer from the DM variations. This discrepancy is likely due to the DM variations including contributions from density fluctuations beyond the pulsar's in situ environment probed by the bow shock, which evidently exhibits stronger density fluctuations than elsewhere along the pulsar LoS (including the possible foreground HII region). Future modeling of the $C_{\rm n}^2$ distribution along the pulsar sightline may aid in disentangling the contributions of local and non-local plasma to the DM variations observed. The small diffractive scintillation timescale we infer for this pulsar also suggests that it would benefit from high time-resolution study of the scintillation, e.g. with cyclic spectroscopy \citep{turner2024}.

\section{Summary}

In this work we studied the impact of HII regions on DM variations probed through LOFAR pulsar timing observations. 
By crossmatching the LOFAR pulsar sample against the WISE and HH14 HII region catalogues, we identified six pulsars with a positive crossmatch along their LoS. 
Three of these were excluded due to insufficient S/N, leaving PSRs~J0358+5413, J0407+1607, and J2225+6535 as the final sample for analysis.
For each of the three pulsars we characterised the DM time series and computed the structure function, from which we inferred $\hat{C}_n^2$ and then extracted the power spectrum of electron-density fluctuations.
To assess whether the inferred turbulence amplitudes are enhanced with respect to the general ISM, we compared our results against a control sample of 171 pulsars with no HII region along their LoS.
We find systematically higher $\hat{C}_n^2$ values for PSRs~J0358+5413 and J2225+6535, confirming enhanced density fluctuations along their LoS.
For PSR~J0407+1607, the large uncertainties prevent us from drawing any firm conclusion.
We complemented the DM variation analysis with a study of RISS, from which we derived the diffractive scintillation timescale and used it to anchor the DM structure function. 
The extrapolated power laws do not simultaneously reproduce the behaviour at small and large lags, with PSR~J2225+6535 showing the closest agreement. 
For PSR~J0358+5413, the diffractive timescale derived from RISS analysis is consistent with the independent measurements of \cite{Wang2018A&A}.

Finally, future observations of these and other pulsars at multiple radio frequencies, with an expanded sample of lines of sight intersecting HII regions, will help clarify the extent to which ionised structures contribute to the observed DM variations.


\begin{acknowledgements}
The authors thank James Cordes for discussions that contributed to this work.
FI, CT, AP are supported by the Istituto Nazionale di Astrofisica (INAF).
SKO is funded by the Brinson Foundation through the Brinson Prize Fellowship Program, and is a member of the NANOGrav Physics Frontiers Center (NSF PHY-2020265).
JPWV acknowledges support from the National Science Foundation (NSF) AccelNet award No. 2114721.
JW acknowledges support by the BMBF Verbundforschung under the grant 05A23PC2.
AC acknowledges financial support from the "Programme National de Cosmologie et Galaxies" (PNCG), "Programme National Hautes Energies" (PNHE) and "Programme National Gravitation, Références, Astronomie, Métrologie" (PNGRAM) of CNRS/INSU, France. AC acknowledges financial support from Agence Nationale de la Recherche (ANR-18-CE31-0015), France.
This paper is based on data obtained with the German stations of the International LOFAR Telescope (ILT), constructed by ASTRON [van Haarlem et al. (2013)], during station-owners time. In this work we made use of data from the Effelsberg (DE601) LOFAR station funded by the Max-Planck-Gesellschaft; the Unterweilenbach (DE602) LOFAR station funded by the Max-Planck-Institut für Astrophysik, Garching; the Tautenburg (DE603) LOFAR station funded by the State of Thuringia, supported by the European Union (EFRE) and the Federal Ministry of Education and Research (BMBF) Verbundforschung project D-LOFAR I (grant 05A08ST1); the Potsdam (DE604) LOFAR station funded by the Leibniz-Institut für Astrophysik, Potsdam; the Jülich (DE605) LOFAR station supported by the BMBF Verbundforschung project D-LOFAR I (grant 05A08LJ1); and the Norderstedt (DE609) LOFAR station funded by the BMBF Verbundforschung project D-LOFAR II (grant 05A11LJ1). The observations of the German LOFAR stations were carried out in the stand-alone GLOW mode (German LOng-Wavelength array), which is technically operated and supported by the Max-Planck-Institut für Radioastronomie, the Forschungszentrum Jülich and Bielefeld University. We acknowledge support and operation of the GLOW network, computing and storage facilities by the FZ-Jülich, the MPIfR and Bielefeld University and financial support from BMBF D-LOFAR III (grant 05A14PBA), D-LOFAR IV (grant 05A17PBA), D-LOFAR 2.0 (grant 05A20PB1) and D-LOFAR-ERIC (grant 05A23PB1), and by the states of Nordrhein-Westfalia and Hamburg.

\end{acknowledgements}

\bibliographystyle{aa}
\bibliography{./bibliography}

@ARTICLE{vanHaarlem2013A&A,
       author = {{van Haarlem}, M.~P. and {Wise}, M.~W. and {Gunst}, A.~W. and {Heald}, G. and {McKean}, J.~P. and {Hessels}, J.~W.~T. and {de Bruyn}, A.~G. and {Nijboer}, R. and {Swinbank}, J. and {Fallows}, R. and {Brentjens}, M. and {Nelles}, A. and {Beck}, R. and {Falcke}, H. and {Fender}, R. and {H{\"o}randel}, J. and {Koopmans}, L.~V.~E. and {Mann}, G. and {Miley}, G. and {R{\"o}ttgering}, H. and {Stappers}, B.~W. and {Wijers}, R.~A.~M.~J. and {Zaroubi}, S. and {van den Akker}, M. and {Alexov}, A. and {Anderson}, J. and {Anderson}, K. and {van Ardenne}, A. and {Arts}, M. and {Asgekar}, A. and {Avruch}, I.~M. and {Batejat}, F. and {B{\"a}hren}, L. and {Bell}, M.~E. and {Bell}, M.~R. and {van Bemmel}, I. and {Bennema}, P. and {Bentum}, M.~J. and {Bernardi}, G. and {Best}, P. and {B{\^\i}rzan}, L. and {Bonafede}, A. and {Boonstra}, A.-J. and {Braun}, R. and {Bregman}, J. and {Breitling}, F. and {van de Brink}, R.~H. and {Broderick}, J. and {Broekema}, P.~C. and {Brouw}, W.~N. and {Br{\"u}ggen}, M. and {Butcher}, H.~R. and {van Cappellen}, W. and {Ciardi}, B. and {Coenen}, T. and {Conway}, J. and {Coolen}, A. and {Corstanje}, A. and {Damstra}, S. and {Davies}, O. and {Deller}, A.~T. and {Dettmar}, R.-J. and {van Diepen}, G. and {Dijkstra}, K. and {Donker}, P. and {Doorduin}, A. and {Dromer}, J. and {Drost}, M. and {van Duin}, A. and {Eisl{\"o}ffel}, J. and {van Enst}, J. and {Ferrari}, C. and {Frieswijk}, W. and {Gankema}, H. and {Garrett}, M.~A. and {de Gasperin}, F. and {Gerbers}, M. and {de Geus}, E. and {Grie{\ss}meier}, J.-M. and {Grit}, T. and {Gruppen}, P. and {Hamaker}, J.~P. and {Hassall}, T. and {Hoeft}, M. and {Holties}, H.~A. and {Horneffer}, A. and {van der Horst}, A. and {van Houwelingen}, A. and {Huijgen}, A. and {Iacobelli}, M. and {Intema}, H. and {Jackson}, N. and {Jelic}, V. and {de Jong}, A. and {Juette}, E. and {Kant}, D. and {Karastergiou}, A. and {Koers}, A. and {Kollen}, H. and {Kondratiev}, V.~I. and {Kooistra}, E. and {Koopman}, Y. and {Koster}, A. and {Kuniyoshi}, M. and {Kramer}, M. and {Kuper}, G. and {Lambropoulos}, P. and {Law}, C. and {van Leeuwen}, J. and {Lemaitre}, J. and {Loose}, M. and {Maat}, P. and {Macario}, G. and {Markoff}, S. and {Masters}, J. and {McFadden}, R.~A. and {McKay-Bukowski}, D. and {Meijering}, H. and {Meulman}, H. and {Mevius}, M. and {Middelberg}, E. and {Millenaar}, R. and {Miller-Jones}, J.~C.~A. and {Mohan}, R.~N. and {Mol}, J.~D. and {Morawietz}, J. and {Morganti}, R. and {Mulcahy}, D.~D. and {Mulder}, E. and {Munk}, H. and {Nieuwenhuis}, L. and {van Nieuwpoort}, R. and {Noordam}, J.~E. and {Norden}, M. and {Noutsos}, A. and {Offringa}, A.~R. and {Olofsson}, H. and {Omar}, A. and {Orr{\'u}}, E. and {Overeem}, R. and {Paas}, H. and {Pandey-Pommier}, M. and {Pandey}, V.~N. and {Pizzo}, R. and {Polatidis}, A. and {Rafferty}, D. and {Rawlings}, S. and {Reich}, W. and {de Reijer}, J.-P. and {Reitsma}, J. and {Renting}, G.~A. and {Riemers}, P. and {Rol}, E. and {Romein}, J.~W. and {Roosjen}, J. and {Ruiter}, M. and {Scaife}, A. and {van der Schaaf}, K. and {Scheers}, B. and {Schellart}, P. and {Schoenmakers}, A. and {Schoonderbeek}, G. and {Serylak}, M. and {Shulevski}, A. and {Sluman}, J. and {Smirnov}, O. and {Sobey}, C. and {Spreeuw}, H. and {Steinmetz}, M. and {Sterks}, C.~G.~M. and {Stiepel}, H.-J. and {Stuurwold}, K. and {Tagger}, M. and {Tang}, Y. and {Tasse}, C. and {Thomas}, I. and {Thoudam}, S. and {Toribio}, M.~C. and {van der Tol}, B. and {Usov}, O. and {van Veelen}, M. and {van der Veen}, A.-J. and {ter Veen}, S. and {Verbiest}, J.~P.~W. and {Vermeulen}, R. and {Vermaas}, N. and {Vocks}, C. and {Vogt}, C. and {de Vos}, M. and {van der Wal}, E. and {van Weeren}, R. and {Weggemans}, H. and {Weltevrede}, P. and {White}, S. and {Wijnholds}, S.~J. and {Wilhelmsson}, T. and {Wucknitz}, O. and {Yatawatta}, S. and {Zarka}, P. and {Zensus}, A.},
        title = "{LOFAR: The LOw-Frequency ARray}",
      journal = {\aap},
         year = 2013,
        month = aug,
       volume = {556},
          eid = {A2},
        pages = {A2},
          doi = {10.1051/0004-6361/201220873},
archivePrefix = {arXiv},
       eprint = {1305.3550},
 primaryClass = {astro-ph.IM},
       adsurl = {https://ui.adsabs.harvard.edu/abs/2013A&A...556A...2V}
}

@ARTICLE{Kondratiev2016A&A,
       author = {{Kondratiev}, V.~I. and {Verbiest}, J.~P.~W. and {Hessels}, J.~W.~T. and {Bilous}, A.~V. and {Stappers}, B.~W. and {Kramer}, M. and {Keane}, E.~F. and {Noutsos}, A. and {Os{\l}owski}, S. and {Breton}, R.~P. and {Hassall}, T.~E. and {Alexov}, A. and {Cooper}, S. and {Falcke}, H. and {Grie{\ss}meier}, J.-M. and {Karastergiou}, A. and {Kuniyoshi}, M. and {Pilia}, M. and {Sobey}, C. and {ter Veen}, S. and {van Leeuwen}, J. and {Weltevrede}, P. and {Bell}, M.~E. and {Broderick}, J.~W. and {Corbel}, S. and {Eisl{\"o}ffel}, J. and {Markoff}, S. and {Rowlinson}, A. and {Swinbank}, J.~D. and {Wijers}, R.~A.~M.~J. and {Wijnands}, R. and {Zarka}, P.},
        title = "{A LOFAR census of millisecond pulsars}",
      journal = {\aap},
         year = 2016,
        month = jan,
       volume = {585},
          eid = {A128},
        pages = {A128},
          doi = {10.1051/0004-6361/201527178},
archivePrefix = {arXiv},
       eprint = {1508.02948},
 primaryClass = {astro-ph.HE},
       adsurl = {https://ui.adsabs.harvard.edu/abs/2016A&A...585A.128K}
}

@ARTICLE{Bilous2016A&A,
       author = {{Bilous}, A.~V. and {Kondratiev}, V.~I. and {Kramer}, M. and {Keane}, E.~F. and {Hessels}, J.~W.~T. and {Stappers}, B.~W. and {Malofeev}, V.~M. and {Sobey}, C. and {Breton}, R.~P. and {Cooper}, S. and {Falcke}, H. and {Karastergiou}, A. and {Michilli}, D. and {Os{\l}owski}, S. and {Sanidas}, S. and {ter Veen}, S. and {van Leeuwen}, J. and {Verbiest}, J.~P.~W. and {Weltevrede}, P. and {Zarka}, P. and {Grie{\ss}meier}, J.-M. and {Serylak}, M. and {Bell}, M.~E. and {Broderick}, J.~W. and {Eisl{\"o}ffel}, J. and {Markoff}, S. and {Rowlinson}, A.},
        title = "{A LOFAR census of non-recycled pulsars: average profiles, dispersion measures, flux densities, and spectra}",
      journal = {\aap},
         year = 2016,
        month = jun,
       volume = {591},
          eid = {A134},
        pages = {A134},
          doi = {10.1051/0004-6361/201527702},
archivePrefix = {arXiv},
       eprint = {1511.01767},
 primaryClass = {astro-ph.SR},
       adsurl = {https://ui.adsabs.harvard.edu/abs/2016A&A...591A.134B}
}

@ARTICLE{Donner2020A&A,
       author = {{Donner}, J.~Y. and {Verbiest}, J.~P.~W. and {Tiburzi}, C. and {Os{\l}owski}, S. and {K{\"u}nsem{\"o}ller}, J. and {Bak Nielsen}, A.-S. and {Grie{\ss}meier}, J.-M. and {Serylak}, M. and {Kramer}, M. and {Anderson}, J.~M. and {Wucknitz}, O. and {Keane}, E. and {Kondratiev}, V. and {Sobey}, C. and {McKee}, J.~W. and {Bilous}, A.~V. and {Breton}, R.~P. and {Br{\"u}ggen}, M. and {Ciardi}, B. and {Hoeft}, M. and {van Leeuwen}, J. and {Vocks}, C.},
        title = "{Dispersion measure variability for 36 millisecond pulsars at 150 MHz with LOFAR}",
      journal = {\aap},
         year = 2020,
        month = dec,
       volume = {644},
          eid = {A153},
        pages = {A153},
          doi = {10.1051/0004-6361/202039517},
archivePrefix = {arXiv},
       eprint = {2011.13742},
 primaryClass = {astro-ph.HE},
       adsurl = {https://ui.adsabs.harvard.edu/abs/2020A&A...644A.153D}
}

@PHDTHESIS{DonnerJ_thesis_2022,
       author = {{Donner}, Julian Y.},
        title = "{Studies of the Ionised Interstellar Medium at Low Radio Frequencies using LOFAR }",
       school = {Universität Bielefeld, Bielefeld (Germany)},
         year = 2022,
         url = {https://pub.uni-bielefeld.de/download/2963304/2963305/Dissertation_Julian_Donner_2022.pdf}
}

@ARTICLE{Tiburzi2021A&A,
       author = {{Tiburzi}, C. and {Shaifullah}, G.~M. and {Bassa}, C.~G. and {Zucca}, P. and {Verbiest}, J.~P.~W. and {Porayko}, N.~K. and {van der Wateren}, E. and {Fallows}, R.~A. and {Main}, R.~A. and {Janssen}, G.~H. and {Anderson}, J.~M. and {Bak Nielsen}, A.-S. and {Donner}, J.~Y. and {Keane}, E.~F. and {K{\"u}nsem{\"o}ller}, J. and {Os{\l}owski}, S. and {Grie{\ss}meier}, J.-M. and {Serylak}, M. and {Br{\"u}ggen}, M. and {Ciardi}, B. and {Dettmar}, R.-J. and {Hoeft}, M. and {Kramer}, M. and {Mann}, G. and {Vocks}, C.},
        title = "{The impact of solar wind variability on pulsar timing}",
      journal = {\aap},
         year = 2021,
        month = mar,
       volume = {647},
          eid = {A84},
        pages = {A84},
          doi = {10.1051/0004-6361/202039846},
archivePrefix = {arXiv},
       eprint = {2012.11726},
 primaryClass = {astro-ph.HE},
       adsurl = {https://ui.adsabs.harvard.edu/abs/2021A&A...647A..84T}
}

@ARTICLE{Tiburzi2019MNRAS,
       author = {{Tiburzi}, C. and {Verbiest}, J.~P.~W. and {Shaifullah}, G.~M. and {Janssen}, G.~H. and {Anderson}, J.~M. and {Horneffer}, A. and {K{\"u}nsem{\"o}ller}, J. and {Os{\l}owski}, S. and {Donner}, J.~Y. and {Kramer}, M. and {Kumari}, A. and {Porayko}, N.~K. and {Zucca}, P. and {Ciardi}, B. and {Dettmar}, R.-J. and {Grie{\ss}meier}, J.-M. and {Hoeft}, M. and {Serylak}, M.},
        title = "{On the usefulness of existing solar wind models for pulsar timing corrections}",
      journal = {\mnras},
         year = 2019,
        month = jul,
       volume = {487},
       number = {1},
        pages = {394-408},
          doi = {10.1093/mnras/stz1278},
archivePrefix = {arXiv},
       eprint = {1905.02989},
 primaryClass = {astro-ph.HE},
       adsurl = {https://ui.adsabs.harvard.edu/abs/2019MNRAS.487..394T}
}

@ARTICLE{Taylor1992RSPTA,
       author = {{Taylor}, J.~H.},
        title = "{Pulsar Timing and Relativistic Gravity}",
      journal = {Philosophical Transactions of the Royal Society of London Series A},
         year = 1992,
        month = oct,
       volume = {341},
       number = {1660},
        pages = {117-134},
          doi = {10.1098/rsta.1992.0088},
       adsurl = {https://ui.adsabs.harvard.edu/abs/1992RSPTA.341..117T}
}

@ARTICLE{Ocker2024ApJ,
       author = {{Ocker}, Stella Koch and {Anderson}, Loren D. and {Lazio}, T. Joseph W. and {Cordes}, James M. and {Ravi}, Vikram},
        title = "{Implications for Galactic Electron Density Structure from Pulsar Sightlines Intersecting H II Regions}",
      journal = {\apj},
         year = 2024,
        month = oct,
       volume = {974},
       number = {1},
          eid = {10},
        pages = {10},
          doi = {10.3847/1538-4357/ad6a51},
archivePrefix = {arXiv},
       eprint = {2406.07664},
 primaryClass = {astro-ph.GA},
       adsurl = {https://ui.adsabs.harvard.edu/abs/2024ApJ...974...10O}
}

@software{Ellis2020zndo,
       author = {{Ellis}, Justin A. and {Vallisneri}, Michele and {Taylor}, Stephen R. and {Baker}, Paul T.},
        title = "{ENTERPRISE: Enhanced Numerical Toolbox Enabling a Robust PulsaR Inference SuitE}",
         year = 2020,
        month = sep,
          eid = {10.5281/zenodo.4059815},
          doi = {10.5281/zenodo.4059815},
      version = {v3.0.0},
    publisher = {Zenodo},
       adsurl = {https://ui.adsabs.harvard.edu/abs/2020zndo...4059815E}
}

@ARTICLE{Chalumeau2022MNRAS,
       author = {{Chalumeau}, A. and {Babak}, S. and {Petiteau}, A. and {Chen}, S. and {Samajdar}, A. and {Caballero}, R.~N. and {Theureau}, G. and {Guillemot}, L. and {Desvignes}, G. and {Parthasarathy}, A. and {Liu}, K. and {Shaifullah}, G. and {Hu}, H. and {van der Wateren}, E. and {Antoniadis}, J. and {Bak Nielsen}, A.-S. and {Bassa}, C.~G. and {Berthereau}, A. and {Burgay}, M. and {Champion}, D.~J. and {Cognard}, I. and {Falxa}, M. and {Ferdman}, R.~D. and {Freire}, P.~C.~C. and {Gair}, J.~R. and {Graikou}, E. and {Guo}, Y.~J. and {Jang}, J. and {Janssen}, G.~H. and {Karuppusamy}, R. and {Keith}, M.~J. and {Kramer}, M. and {Lee}, K.~J. and {Liu}, X.~J. and {Lyne}, A.~G. and {Main}, R.~A. and {McKee}, J.~W. and {Mickaliger}, M.~B. and {Perera}, B.~B.~P. and {Perrodin}, D. and {Porayko}, N.~K. and {Possenti}, A. and {Sanidas}, S.~A. and {Sesana}, A. and {Speri}, L. and {Stappers}, B.~W. and {Tiburzi}, C. and {Vecchio}, A. and {Verbiest}, J.~P.~W. and {Wang}, J. and {Wang}, L. and {Xu}, H.},
        title = "{Noise analysis in the European Pulsar Timing Array data release 2 and its implications on the gravitational-wave background search}",
      journal = {\mnras},
         year = 2022,
        month = feb,
       volume = {509},
       number = {4},
        pages = {5538-5558},
          doi = {10.1093/mnras/stab3283},
archivePrefix = {arXiv},
       eprint = {2111.05186},
 primaryClass = {astro-ph.HE},
       adsurl = {https://ui.adsabs.harvard.edu/abs/2022MNRAS.509.5538C}
}

@ARTICLE{Iraci2024A&A,
       author = {{Iraci}, F. and {Chalumeau}, A. and {Tiburzi}, C. and {Verbiest}, J.~P.~W. and {Possenti}, A. and {Shaifullah}, G.~M. and {Susarla}, S.~C. and {Krishnakumar}, M.~A. and {Lam}, M.~T. and {Cromartie}, H.~T. and {Kerr}, M. and {Grie{\ss}meier}, Jean-Mathias},
        title = "{Pulsar timing methods for evaluating dispersion measure time series}",
      journal = {\aap},
         year = 2024,
        month = dec,
       volume = {692},
          eid = {A170},
        pages = {A170},
          doi = {10.1051/0004-6361/202450740},
archivePrefix = {arXiv},
       eprint = {2410.22170},
 primaryClass = {astro-ph.HE},
       adsurl = {https://ui.adsabs.harvard.edu/abs/2024A&A...692A.170I}
}

@ARTICLE{Anderson2014ApJS,
       author = {{Anderson}, L.~D. and {Bania}, T.~M. and {Balser}, Dana S. and {Cunningham}, V. and {Wenger}, T.~V. and {Johnstone}, B.~M. and {Armentrout}, W.~P.},
        title = "{The WISE Catalog of Galactic H II Regions}",
      journal = {\apjs},
         year = 2014,
        month = may,
       volume = {212},
       number = {1},
          eid = {1},
        pages = {1},
          doi = {10.1088/0067-0049/212/1/1},
archivePrefix = {arXiv},
       eprint = {1312.6202},
 primaryClass = {astro-ph.GA},
       adsurl = {https://ui.adsabs.harvard.edu/abs/2014ApJS..212....1A}
}

@ARTICLE{HouHan2014A&A,
       author = {{Hou}, L.~G. and {Han}, J.~L.},
        title = "{The observed spiral structure of the Milky Way}",
      journal = {\aap},
         year = 2014,
        month = sep,
       volume = {569},
          eid = {A125},
        pages = {A125},
          doi = {10.1051/0004-6361/201424039},
archivePrefix = {arXiv},
       eprint = {1407.7331},
 primaryClass = {astro-ph.GA},
       adsurl = {https://ui.adsabs.harvard.edu/abs/2014A&A...569A.125H}
}

@ARTICLE{Keith2013MNRAS,
       author = {{Keith}, M.~J. and {Coles}, W. and {Shannon}, R.~M. and {Hobbs}, G.~B. and {Manchester}, R.~N. and {Bailes}, M. and {Bhat}, N.~D.~R. and {Burke-Spolaor}, S. and {Champion}, D.~J. and {Chaudhary}, A. and {Hotan}, A.~W. and {Khoo}, J. and {Kocz}, J. and {Os{\l}owski}, S. and {Ravi}, V. and {Reynolds}, J.~E. and {Sarkissian}, J. and {van Straten}, W. and {Yardley}, D.~R.~B.},
        title = "{Measurement and correction of variations in interstellar dispersion in high-precision pulsar timing}",
      journal = {\mnras},
         year = 2013,
        month = mar,
       volume = {429},
       number = {3},
        pages = {2161-2174},
          doi = {10.1093/mnras/sts486},
archivePrefix = {arXiv},
       eprint = {1211.5887},
 primaryClass = {astro-ph.GA},
       adsurl = {https://ui.adsabs.harvard.edu/abs/2013MNRAS.429.2161K}
}

@ARTICLE{Ocker2021ApJ,
       author = {{Ocker}, Stella Koch and {Cordes}, James M. and {Chatterjee}, Shami and {Dolch}, Timothy},
        title = "{An In Situ Study of Turbulence near Stellar Bow Shocks}",
      journal = {\apj},
         year = 2021,
        month = dec,
       volume = {922},
       number = {2},
          eid = {233},
        pages = {233},
          doi = {10.3847/1538-4357/ac2b28},
archivePrefix = {arXiv},
       eprint = {2107.10371},
 primaryClass = {astro-ph.GA},
       adsurl = {https://ui.adsabs.harvard.edu/abs/2021ApJ...922..233O}
}

@ARTICLE{Lam2016ApJ,
       author = {{Lam}, M.~T. and {Cordes}, J.~M. and {Chatterjee}, S. and {Jones}, M.~L. and {McLaughlin}, M.~A. and {Armstrong}, J.~W.},
        title = "{Systematic and Stochastic Variations in Pulsar Dispersion Measures}",
      journal = {\apj},
         year = 2016,
        month = apr,
       volume = {821},
       number = {1},
          eid = {66},
        pages = {66},
          doi = {10.3847/0004-637X/821/1/66},
archivePrefix = {arXiv},
       eprint = {1512.02203},
 primaryClass = {astro-ph.HE},
       adsurl = {https://ui.adsabs.harvard.edu/abs/2016ApJ...821...66L}
}

@ARTICLE{Cordes1998ApJ,
       author = {{Cordes}, J.~M. and {Rickett}, B.~J.},
        title = "{Diffractive Interstellar Scintillation Timescales and Velocities}",
      journal = {\apj},
         year = 1998,
        month = nov,
       volume = {507},
       number = {2},
        pages = {846-860},
          doi = {10.1086/306358},
       adsurl = {https://ui.adsabs.harvard.edu/abs/1998ApJ...507..846C}
}

@ARTICLE{Lentati2013PhRvD,
       author = {{Lentati}, Lindley and {Alexander}, P. and {Hobson}, M.~P. and {Taylor}, S. and {Gair}, J. and {Balan}, S.~T. and {van Haasteren}, R.},
        title = "{Hyper-efficient model-independent Bayesian method for the analysis of pulsar timing data}",
      journal = {\prd},
         year = 2013,
        month = may,
       volume = {87},
       number = {10},
          eid = {104021},
        pages = {104021},
          doi = {10.1103/PhysRevD.87.104021},
archivePrefix = {arXiv},
       eprint = {1210.3578},
 primaryClass = {astro-ph.IM},
       adsurl = {https://ui.adsabs.harvard.edu/abs/2013PhRvD..87j4021L}
}

@ARTICLE{Iraci2025A&A,
       author = {{Iraci}, F. and {Chalumeau}, A. and {Tiburzi}, C. and {Verbiest}, J.~P.~W. and {Possenti}, A. and {Susarla}, S.~C. and {Krishnakumar}, M.~A. and {Shaifullah}, G.~M. and {Antoniadis}, J. and {Bagchi}, M. and {Bassa}, C. and {Caballero}, R.~N. and {Cecconi}, B. and {Chen}, S. and {Chowdhury}, S. and {Ciardi}, B. and {Cognard}, I. and {Corbel}, S. and {Desai}, S. and {Deb}, D. and {Girard}, J. and {Golden}, A. and {Grie{\ss}meier}, J.-M. and {Guillemot}, L. and {Hoeft}, M. and {Hu}, H. and {Jankowski}, F. and {Janssen}, G. and {Joshi}, B.~C. and {Kala}, S. and {Keane}, E. and {Nobleson}, K. and {Konovalenko}, A. and {Kravtsov}, I. and {Kramer}, M. and {Liu}, K. and {Parthasarathy}, A. and {Rana}, P. and {Schwarz}, D. and {Singha}, J. and {Srivastava}, A. and {Takahashi}, K. and {Tarafdar}, P. and {Theureau}, G. and {Ulyanov}, O. and {Vocks}, C. and {Wang}, J. and {Zakharenko}, V. and {Zarka}, P.},
        title = "{Combining the second data release of the European Pulsar Timing Array with low-frequency pulsar data}",
      journal = {\aap},
         year = 2025,
        month = dec,
       volume = {704},
          eid = {A109},
        pages = {A109},
          doi = {10.1051/0004-6361/202555516},
archivePrefix = {arXiv},
       eprint = {2510.04639},
 primaryClass = {astro-ph.HE},
       adsurl = {https://ui.adsabs.harvard.edu/abs/2025A&A...704A.109I}
}

@ARTICLE{Rickett1977ARA&A,
       author = {{Rickett}, B.~J.},
        title = "{Interstellar scattering and scintillation of radio waves.}",
      journal = {\araa},
         year = 1977,
        month = jan,
       volume = {15},
        pages = {479-504},
          doi = {10.1146/annurev.aa.15.090177.002403},
       adsurl = {https://ui.adsabs.harvard.edu/abs/1977ARA&A..15..479R}
}

@ARTICLE{Rickett1986ApJ,
       author = {{Rickett}, B.~J.},
        title = "{Refractive Interstellar Scintillations of Radio Sources}",
      journal = {\apj},
         year = 1986,
        month = aug,
       volume = {307},
        pages = {564},
          doi = {10.1086/164444},
       adsurl = {https://ui.adsabs.harvard.edu/abs/1986ApJ...307..564R}
}

@ARTICLE{Cordes1986ApJ,
       author = {{Cordes}, J.~M. and {Pidwerbetsky}, A. and {Lovelace}, R.~V.~E.},
        title = "{Refractive and Diffractive Scattering in the Interstellar Medium}",
      journal = {\apj},
         year = 1986,
        month = nov,
       volume = {310},
        pages = {737},
          doi = {10.1086/164728},
       adsurl = {https://ui.adsabs.harvard.edu/abs/1986ApJ...310..737C}
}

@ARTICLE{Coles1987ApJ,
       author = {{Coles}, W.~A. and {Frehlich}, R.~G. and {Rickett}, B.~J. and {Codona}, J.~L.},
        title = "{Refractive Scintillation in the Interstellar Medium}",
      journal = {\apj},
         year = 1987,
        month = apr,
       volume = {315},
        pages = {666},
          doi = {10.1086/165168},
       adsurl = {https://ui.adsabs.harvard.edu/abs/1987ApJ...315..666C}
}

@ARTICLE{Rickett1990ARA&A,
       author = {{Rickett}, B.~J.},
        title = "{Radio propagation through the turbulent interstellar plasma.}",
      journal = {\araa},
         year = 1990,
        month = jan,
       volume = {28},
        pages = {561-605},
          doi = {10.1146/annurev.aa.28.090190.003021},
       adsurl = {https://ui.adsabs.harvard.edu/abs/1990ARA&A..28..561R}
}

@article{Romani1986mnras,
    author = {Romani, Roger W. and Narayan, Ramesh and Blandford, Roger},
    title = {Refractive effects in pulsar scintillation},
    journal = {Monthly Notices of the Royal Astronomical Society},
    volume = {220},
    number = {1},
    pages = {19-49},
    year = {1986},
    month = {05},
    issn = {0035-8711},
    doi = {10.1093/mnras/220.1.19},
    url = {https://doi.org/10.1093/mnras/220.1.19},
    eprint = {https://academic.oup.com/mnras/article-pdf/220/1/19/2894151/mnras220-0019.pdf},
}

@ARTICLE{Daszuta2013MNRAS,
       author = {{Daszuta}, M. and {Lewandowski}, W. and {Kijak}, J.},
        title = "{Scintillation observations of PSR B0823+26}",
      journal = {\mnras},
         year = 2013,
        month = dec,
       volume = {436},
       number = {3},
        pages = {2492-2499},
          doi = {10.1093/mnras/stt1750},
archivePrefix = {arXiv},
       eprint = {1310.8076},
 primaryClass = {astro-ph.HE},
       adsurl = {https://ui.adsabs.harvard.edu/abs/2013MNRAS.436.2492D}
}

@ARTICLE{Krishnakumar2015ApJ,
       author = {{Krishnakumar}, M.~A. and {Mitra}, D. and {Naidu}, A. and {Joshi}, B.~C. and {Manoharan}, P.~K.},
        title = "{Scatter Broadening Measurements of 124 Pulsars At 327 Mhz}",
      journal = {\apj},
         year = 2015,
        month = may,
       volume = {804},
       number = {1},
          eid = {23},
        pages = {23},
          doi = {10.1088/0004-637X/804/1/23},
archivePrefix = {arXiv},
       eprint = {1501.05401},
 primaryClass = {astro-ph.HE},
       adsurl = {https://ui.adsabs.harvard.edu/abs/2015ApJ...804...23K}
}

@ARTICLE{Finkbeiner2003ApJ,
       author = {{Finkbeiner}, Douglas P.},
        title = "{A Full-Sky H{\ensuremath{\alpha}} Template for Microwave Foreground Prediction}",
      journal = {\apjs},
         year = 2003,
        month = jun,
       volume = {146},
       number = {2},
        pages = {407-415},
          doi = {10.1086/374411},
archivePrefix = {arXiv},
       eprint = {astro-ph/0301558},
 primaryClass = {astro-ph},
       adsurl = {https://ui.adsabs.harvard.edu/abs/2003ApJS..146..407F}
}

@ARTICLE{Ocker2026ApJ,
       author = {{Ocker}, Stella Koch and {Cordes}, James M.},
        title = "{NE2025: An Updated Electron Density Model for the Galactic Interstellar Medium}",
      journal = {\apj},
         year = 2026,
        month = may,
       volume = {1002},
       number = {1},
          eid = {3},
        pages = {3},
          doi = {10.3847/1538-4357/ae5825},
archivePrefix = {arXiv},
       eprint = {2602.11838},
 primaryClass = {astro-ph.GA},
       adsurl = {https://ui.adsabs.harvard.edu/abs/2026ApJ..1002....3O}
}

@ARTICLE{CordesLazio2002,
       author = {{Cordes}, J.~M. and {Lazio}, T.~J.~W.},
        title = "{NE2001.I. A New Model for the Galactic Distribution of Free Electrons and its Fluctuations}",
      journal = {arXiv e-prints},
         year = 2002,
        month = jul,
          eid = {astro-ph/0207156},
        pages = {astro-ph/0207156},
          doi = {10.48550/arXiv.astro-ph/0207156},
archivePrefix = {arXiv},
       eprint = {astro-ph/0207156},
 primaryClass = {astro-ph},
       adsurl = {https://ui.adsabs.harvard.edu/abs/2002astro.ph..7156C}
}

@ARTICLE{Hobbs2006MNRAS,
       author = {{Hobbs}, G.~B. and {Edwards}, R.~T. and {Manchester}, R.~N.},
        title = "{TEMPO2, a new pulsar-timing package - I. An overview}",
      journal = {\mnras},
         year = 2006,
        month = jun,
       volume = {369},
       number = {2},
        pages = {655-672},
          doi = {10.1111/j.1365-2966.2006.10302.x},
archivePrefix = {arXiv},
       eprint = {astro-ph/0603381},
 primaryClass = {astro-ph},
       adsurl = {https://ui.adsabs.harvard.edu/abs/2006MNRAS.369..655H}
}

@ARTICLE{Chatterjee2004ApJ,
       author = {{Chatterjee}, S. and {Cordes}, J.~M. and {Vlemmings}, W.~H.~T. and {Arzoumanian}, Z. and {Goss}, W.~M. and {Lazio}, T.~J.~W.},
        title = "{Pulsar Parallaxes at 5 GHz with the Very Long Baseline Array}",
      journal = {\apj},
         year = 2004,
        month = mar,
       volume = {604},
       number = {1},
        pages = {339-345},
          doi = {10.1086/381748},
archivePrefix = {arXiv},
       eprint = {astro-ph/0312044},
 primaryClass = {astro-ph},
       adsurl = {https://ui.adsabs.harvard.edu/abs/2004ApJ...604..339C}
}

@ARTICLE{Deller2019ApJ,
       author = {{Deller}, A.~T. and {Goss}, W.~M. and {Brisken}, W.~F. and {Chatterjee}, S. and {Cordes}, J.~M. and {Janssen}, G.~H. and {Kovalev}, Y.~Y. and {Lazio}, T.~J.~W. and {Petrov}, L. and {Stappers}, B.~W. and {Lyne}, A.},
        title = "{Microarcsecond VLBI Pulsar Astrometry with PSR{\ensuremath{\pi}} II. Parallax Distances for 57 Pulsars}",
      journal = {\apj},
         year = 2019,
        month = apr,
       volume = {875},
       number = {2},
          eid = {100},
        pages = {100},
          doi = {10.3847/1538-4357/ab11c7},
archivePrefix = {arXiv},
       eprint = {1808.09046},
 primaryClass = {astro-ph.IM},
       adsurl = {https://ui.adsabs.harvard.edu/abs/2019ApJ...875..100D}
}

@ARTICLE{Edwards2006MNRAS,
       author = {{Edwards}, R.~T. and {Hobbs}, G.~B. and {Manchester}, R.~N.},
        title = "{TEMPO2, a new pulsar timing package - II. The timing model and precision estimates}",
      journal = {\mnras},
         year = 2006,
        month = nov,
       volume = {372},
       number = {4},
        pages = {1549-1574},
          doi = {10.1111/j.1365-2966.2006.10870.x},
archivePrefix = {arXiv},
       eprint = {astro-ph/0607664},
 primaryClass = {astro-ph},
       adsurl = {https://ui.adsabs.harvard.edu/abs/2006MNRAS.372.1549E}
}

@ARTICLE{Wang2018A&A,
       author = {{Wang}, P.~F. and {Han}, J.~L. and {Han}, L. and {Zhang}, J.~H. and {Li}, J.~Q. and {Wang}, C. and {Han}, J. and {Wang}, T. and {Gao}, X.~Y.},
        title = "{Jiamusi pulsar observations. II. Scintillations of ten pulsars}",
      journal = {\aap},
         year = 2018,
        month = oct,
       volume = {618},
          eid = {A186},
        pages = {A186},
          doi = {10.1051/0004-6361/201833215},
archivePrefix = {arXiv},
       eprint = {1808.06406},
 primaryClass = {astro-ph.HE},
       adsurl = {https://ui.adsabs.harvard.edu/abs/2018A&A...618A.186W}
}

@ARTICLE{spangler91,
       author = {{Spangler}, Steven R.},
        title = "{The Dissipation of Magnetohydrodynamic Turbulence Responsible for Interstellar Scintillation and the Heating of the Interstellar Medium}",
      journal = {ApJ},
         year = 1991,
        month = aug,
       volume = {376},
        pages = {540},
          doi = {10.1086/170303},
       adsurl = {https://ui.adsabs.harvard.edu/abs/1991ApJ...376..540S}
}

@ARTICLE{mckee97,
       author = {{McKee}, Christopher F. and {Williams}, Jonathan P.},
        title = "{The Luminosity Function of OB Associations in the Galaxy}",
      journal = {ApJ},
         year = 1997,
        month = feb,
       volume = {476},
       number = {1},
        pages = {144-165},
          doi = {10.1086/303587},
       adsurl = {https://ui.adsabs.harvard.edu/abs/1997ApJ...476..144M}
}

@ARTICLE{harveysmith2011,
       author = {{Harvey-Smith}, L. and {Madsen}, G.~J. and {Gaensler}, B.~M.},
        title = "{Magnetic Fields in Large-diameter H II Regions Revealed by the Faraday Rotation of Compact Extragalactic Radio Sources}",
      journal = {ApJ},
         year = 2011,
        month = aug,
       volume = {736},
       number = {2},
          eid = {83},
        pages = {83},
          doi = {10.1088/0004-637X/736/2/83},
archivePrefix = {arXiv},
       eprint = {1106.0931},
 primaryClass = {astro-ph.GA},
       adsurl = {https://ui.adsabs.harvard.edu/abs/2011ApJ...736...83H}
}

@ARTICLE{ocker2020,
       author = {{Ocker}, Stella Koch and {Cordes}, James M. and {Chatterjee}, Shami},
        title = "{Electron Density Structure of the Local Galactic Disk}",
      journal = {ApJ},
         year = 2020,
        month = jul,
       volume = {897},
       number = {2},
          eid = {124},
        pages = {124},
          doi = {10.3847/1538-4357/ab98f9},
archivePrefix = {arXiv},
       eprint = {2004.11921},
 primaryClass = {astro-ph.GA},
       adsurl = {https://ui.adsabs.harvard.edu/abs/2020ApJ...897..124O}
}

@ARTICLE{mall2022,
       author = {{Mall}, G. and {Main}, R.~A. and {Antoniadis}, J. and {Bassa}, C.~G. and {Burgay}, M. and {Chen}, S. and {Cognard}, I. and {Concu}, R. and {Corongiu}, A. and {Gaikwad}, M. and {Hu}, H. and {Janssen}, G.~H. and {Karuppusamy}, R. and {Kramer}, M. and {Lee}, K.~J. and {Liu}, K. and {McKee}, J.~W. and {Melis}, A. and {Mickaliger}, M.~B. and {Perrodin}, D. and {Pilia}, M. and {Possenti}, A. and {Reardon}, D.~J. and {Sanidas}, S.~A. and {Sprenger}, T. and {Stappers}, B.~W. and {Wang}, L. and {Wucknitz}, O. and {Zhu}, W.~W.},
        title = "{Modelling annual scintillation arc variations in PSR J1643-1224 using the Large European Array for Pulsars}",
      journal = {MNRAS},
         year = 2022,
        month = mar,
       volume = {511},
       number = {1},
        pages = {1104-1114},
          doi = {10.1093/mnras/stac096},
archivePrefix = {arXiv},
       eprint = {2201.04245},
 primaryClass = {astro-ph.HE},
       adsurl = {https://ui.adsabs.harvard.edu/abs/2022MNRAS.511.1104M}
}

@ARTICLE{ocker2024_scintarcs,
       author = {{Ocker}, Stella Koch and {Cordes}, James M. and {Chatterjee}, Shami and {Stinebring}, Daniel R. and {Dolch}, Timothy and {Giannakopoulos}, Christos and {Pelgrims}, Vincent and {McKee}, James W. and {Reardon}, Daniel J.},
        title = "{Pulsar scintillation through thick and thin: bow shocks, bubbles, and the broader interstellar medium}",
      journal = {MNRAS},
         year = 2024,
        month = jan,
       volume = {527},
       number = {3},
        pages = {7568-7587},
          doi = {10.1093/mnras/stad3683},
archivePrefix = {arXiv},
       eprint = {2309.13809},
 primaryClass = {astro-ph.HE},
       adsurl = {https://ui.adsabs.harvard.edu/abs/2024MNRAS.527.7568O}
}

@ARTICLE{jones2017,
       author = {{Jones}, M.~L. and {McLaughlin}, M.~A. and {Lam}, M.~T. and {Cordes}, J.~M. and {Levin}, L. and {Chatterjee}, S. and {Arzoumanian}, Z. and {Crowter}, K. and {Demorest}, P.~B. and {Dolch}, T. and {Ellis}, J.~A. and {Ferdman}, R.~D. and {Fonseca}, E. and {Gonzalez}, M.~E. and {Jones}, G. and {Lazio}, T.~J.~W. and {Nice}, D.~J. and {Pennucci}, T.~T. and {Ransom}, S.~M. and {Stinebring}, D.~R. and {Stairs}, I.~H. and {Stovall}, K. and {Swiggum}, J.~K. and {Zhu}, W.~W.},
        title = "{The NANOGrav Nine-year Data Set: Measurement and Analysis of Variations in Dispersion Measures}",
      journal = {ApJ},
         year = 2017,
        month = jun,
       volume = {841},
       number = {2},
          eid = {125},
        pages = {125},
          doi = {10.3847/1538-4357/aa73df},
archivePrefix = {arXiv},
       eprint = {1612.03187},
 primaryClass = {astro-ph.HE},
       adsurl = {https://ui.adsabs.harvard.edu/abs/2017ApJ...841..125J}
}

@ARTICLE{madison19,
       author = {{Madison}, D.~R. and {Cordes}, J.~M. and {Arzoumanian}, Z. and {Chatterjee}, S. and {Crowter}, K. and {DeCesar}, M.~E. and {Demorest}, P.~B. and {Dolch}, T. and {Ellis}, J.~A. and {Ferdman}, R.~D. and {Ferrara}, E.~C. and {Fonseca}, E. and {Gentile}, P.~A. and {Jones}, G. and {Jones}, M.~L. and {Lam}, M.~T. and {Levin}, L. and {Lorimer}, D.~R. and {Lynch}, R.~S. and {McLaughlin}, M.~A. and {Mingarelli}, C.~M.~F. and {Ng}, C. and {Nice}, D.~J. and {Pennucci}, T.~T. and {Ransom}, S.~M. and {Ray}, P.~S. and {Spiewak}, R. and {Stairs}, I.~H. and {Stovall}, K. and {Swiggum}, J.~K. and {Zhu}, W.~W.},
        title = "{The NANOGrav 11 yr Data Set: Solar Wind Sounding through Pulsar Timing}",
      journal = {ApJ},
         year = 2019,
        month = feb,
       volume = {872},
       number = {2},
          eid = {150},
        pages = {150},
          doi = {10.3847/1538-4357/ab01fd},
archivePrefix = {arXiv},
       eprint = {1808.07078},
 primaryClass = {astro-ph.SR},
       adsurl = {https://ui.adsabs.harvard.edu/abs/2019ApJ...872..150M}
}

@ARTICLE{you2007,
       author = {{You}, X.~P. and {Hobbs}, G. and {Coles}, W.~A. and {Manchester}, R.~N. and {Edwards}, R. and {Bailes}, M. and {Sarkissian}, J. and {Verbiest}, J.~P.~W. and {van Straten}, W. and {Hotan}, A. and {Ord}, S. and {Jenet}, F. and {Bhat}, N.~D.~R. and {Teoh}, A.},
        title = "{Dispersion measure variations and their effect on precision pulsar timing}",
      journal = {MNRAS},
         year = 2007,
        month = jun,
       volume = {378},
       number = {2},
        pages = {493-506},
          doi = {10.1111/j.1365-2966.2007.11617.x},
archivePrefix = {arXiv},
       eprint = {astro-ph/0702366},
 primaryClass = {astro-ph},
       adsurl = {https://ui.adsabs.harvard.edu/abs/2007MNRAS.378..493Y}
}

@ARTICLE{coles2015,
       author = {{Coles}, W.~A. and {Kerr}, M. and {Shannon}, R.~M. and {Hobbs}, G.~B. and {Manchester}, R.~N. and {You}, X.-P. and {Bailes}, M. and {Bhat}, N.~D.~R. and {Burke-Spolaor}, S. and {Dai}, S. and {Keith}, M.~J. and {Levin}, Y. and {Os{\l}owski}, S. and {Ravi}, V. and {Reardon}, D. and {Toomey}, L. and {van Straten}, W. and {Wang}, J.~B. and {Wen}, L. and {Zhu}, X.~J.},
        title = "{Pulsar Observations of Extreme Scattering Events}",
      journal = {ApJ},
         year = 2015,
        month = aug,
       volume = {808},
       number = {2},
          eid = {113},
        pages = {113},
          doi = {10.1088/0004-637X/808/2/113},
archivePrefix = {arXiv},
       eprint = {1506.07948},
 primaryClass = {astro-ph.SR},
       adsurl = {https://ui.adsabs.harvard.edu/abs/2015ApJ...808..113C}
}

@ARTICLE{stinebring2007,
       author = {{Stinebring}, D.},
        title = "{Using pulsar scintillation to probe AU-size structure in the interstellar medium}",
      journal = {Astronomical and Astrophysical Transactions},
         year = 2007,
        month = dec,
       volume = {26},
       number = {6},
        pages = {517-524},
          doi = {10.1080/10556790701614862},
       adsurl = {https://ui.adsabs.harvard.edu/abs/2007A&AT...26..517S}
}

@ARTICLE{xu2018,
       author = {{Xu}, Y.~H. and {Lee}, K.~J. and {Hao}, L.~F. and {Wang}, H.~G. and {Liu}, Z.~Y. and {Yue}, Y.~L. and {Yuan}, J.~P. and {Li}, Z.~X. and {Wang}, M. and {Dong}, J. and {Tan}, J.~J. and {Chen}, W. and {Bai}, J.~M.},
        title = "{Interstellar scintillation observations for PSR B0355+54}",
      journal = {MNRAS},
         year = 2018,
        month = jun,
       volume = {476},
       number = {4},
        pages = {5579-5590},
          doi = {10.1093/mnras/sty566},
archivePrefix = {arXiv},
       eprint = {1803.00220},
 primaryClass = {astro-ph.GA},
       adsurl = {https://ui.adsabs.harvard.edu/abs/2018MNRAS.476.5579X}
}

@ARTICLE{reardon2023,
       author = {{Reardon}, Daniel J. and {Coles}, William A.},
        title = "{Determining electron column density fluctuations in a dominant scattering region using pulsar scintillation}",
      journal = {MNRAS},
         year = 2023,
        month = jun,
       volume = {521},
       number = {4},
        pages = {6392-6400},
          doi = {10.1093/mnras/stad962},
archivePrefix = {arXiv},
       eprint = {2303.16338},
 primaryClass = {astro-ph.HE},
       adsurl = {https://ui.adsabs.harvard.edu/abs/2023MNRAS.521.6392R}
}

@ARTICLE{cordes1993,
       author = {{Cordes}, James M. and {Romani}, Roger W. and {Lundgren}, Scott C.},
        title = "{The Guitar nebula: a bow shock from a slow-spin, high-velocity neutron star}",
      journal = {Nature},
         year = 1993,
        month = mar,
       volume = {362},
       number = {6416},
        pages = {133-135},
          doi = {10.1038/362133a0},
       adsurl = {https://ui.adsabs.harvard.edu/abs/1993Natur.362..133C}
}

@ARTICLE{wilkin1996,
       author = {{Wilkin}, Francis P.},
        title = "{Exact Analytic Solutions for Stellar Wind Bow Shocks}",
      journal = {ApJL},
         year = 1996,
        month = mar,
       volume = {459},
        pages = {L31},
          doi = {10.1086/309939},
       adsurl = {https://ui.adsabs.harvard.edu/abs/1996ApJ...459L..31W}
}

@ARTICLE{chatterjee2002,
       author = {{Chatterjee}, S. and {Cordes}, J.~M.},
        title = "{Bow Shocks from Neutron Stars: Scaling Laws and Hubble Space Telescope Observations of the Guitar Nebula}",
      journal = {ApJ},
         year = 2002,
        month = aug,
       volume = {575},
       number = {1},
        pages = {407-418},
          doi = {10.1086/341139},
archivePrefix = {arXiv},
       eprint = {astro-ph/0201062},
 primaryClass = {astro-ph},
       adsurl = {https://ui.adsabs.harvard.edu/abs/2002ApJ...575..407C}
}

@ARTICLE{chatterjee2004,
       author = {{Chatterjee}, S. and {Cordes}, J.~M.},
        title = "{Smashing the Guitar: An Evolving Neutron Star Bow Shock}",
      journal = {ApJL},
         year = 2004,
        month = jan,
       volume = {600},
       number = {1},
        pages = {L51-L54},
          doi = {10.1086/381498},
archivePrefix = {arXiv},
       eprint = {astro-ph/0311340},
 primaryClass = {astro-ph},
       adsurl = {https://ui.adsabs.harvard.edu/abs/2004ApJ...600L..51C}
}

@ARTICLE{Cordes2003astro,
       author = {{Cordes}, J.~M. and {Lazio}, T.~J.~W.},
        title = "{NE2001. II. Using Radio Propagation Data to Construct a Model for the Galactic Distribution of Free Electrons}",
      journal = {arXiv e-prints},
         year = 2003,
        month = jan,
          eid = {astro-ph/0301598},
        pages = {astro-ph/0301598},
          doi = {10.48550/arXiv.astro-ph/0301598},
archivePrefix = {arXiv},
       eprint = {astro-ph/0301598},
 primaryClass = {astro-ph},
       adsurl = {https://ui.adsabs.harvard.edu/abs/2003astro.ph..1598C}
}

@ARTICLE{cordes1991,
       author = {{Cordes}, J.~M. and {Weisberg}, J.~M. and {Frail}, D.~A. and {Spangler}, S.~R. and {Ryan}, M.},
        title = "{The galactic distribution of free electrons}",
      journal = {Nature},
         year = 1991,
        month = nov,
       volume = {354},
       number = {6349},
        pages = {121-124},
          doi = {10.1038/354121a0},
       adsurl = {https://ui.adsabs.harvard.edu/abs/1991Natur.354..121C}
}

@software{PTMCMC2017,
       author = {{Ellis}, Justin and {Van Haasteren}, Rutger},
        title = "{jellis18/PTMCMCSampler: Official Release}",
         year = 2017,
        month = oct,
          eid = {10.5281/zenodo.1037579},
          doi = {10.5281/zenodo.1037579},
      version = {1.0.0},
    publisher = {Zenodo},
       adsurl = {https://ui.adsabs.harvard.edu/abs/2017zndo...1037579E}
}

@software{libstempo2020,
       author = {{Vallisneri}, Michele},
        title = "{libstempo: Python wrapper for Tempo2}",
 howpublished = {Astrophysics Source Code Library, record ascl:2002.017},
         year = 2020,
        month = feb,
          eid = {ascl:2002.017},
archivePrefix = {ascl},
       eprint = {2002.017},
       adsurl = {https://ui.adsabs.harvard.edu/abs/2020ascl.soft02017V}
}

@ARTICLE{Wu2023MNRAS,
       author = {{Wu}, Ziwei and {Coles}, William A. and {Verbiest}, Joris P.~W. and {Ambalappat}, Krishnakumar Moochickal and {Tiburzi}, Caterina and {Grie{\ss}meier}, Jean-Mathias and {Main}, Robert A. and {Liu}, Yulan and {Kramer}, Michael and {Wucknitz}, Olaf and {Porayko}, Nataliya and {Os{\l}owski}, Stefan and {Nielsen}, Ann-Sofie Bak and {Donner}, Julian Y. and {Hoeft}, Matthias and {Br{\"u}ggen}, Marcus and {Vocks}, Christian and {Dettmar}, Ralf-J{\"u}rgen and {Theureau}, Gilles and {Serylak}, Maciej and {Kondratiev}, Vladislav and {McKee}, James W. and {Shaifullah}, Golam M. and {Kravtsov}, Ihor P. and {Zakharenko}, Vyacheslav V. and {Ulyanov}, Oleg and {Konovalenko}, Olexandr O. and {Zarka}, Philippe and {Cecconi}, Baptiste and {Koopmans}, L{\'e}on V.~E. and {Corbel}, St{\'e}phane},
        title = "{Pulsar scintillation studies with LOFAR: II. Dual-frequency scattering study of PSR J0826+2637 with LOFAR and NenuFAR}",
      journal = {\mnras},
         year = 2023,
        month = apr,
       volume = {520},
       number = {4},
        pages = {5536-5543},
          doi = {10.1093/mnras/stad429},
archivePrefix = {arXiv},
       eprint = {2302.02722},
 primaryClass = {astro-ph.HE},
       adsurl = {https://ui.adsabs.harvard.edu/abs/2023MNRAS.520.5536W}
}

@BOOK{Osterbrock2006,
       author = {{Osterbrock}, Donald E. and {Ferland}, Gary J.},
        title = "{Astrophysics of gaseous nebulae and active galactic nuclei}",
         year = 2006,
       adsurl = {https://ui.adsabs.harvard.edu/abs/2006agna.book.....O}
}

@ARTICLE{Frail1990AJ,
       author = {{Frail}, Dale A. and {Weisberg}, Joel M.},
        title = "{A Critical Evaluation of Pulsar Distance Measurements}",
      journal = {\aj},
         year = 1990,
        month = sep,
       volume = {100},
        pages = {743},
          doi = {10.1086/115556},
       adsurl = {https://ui.adsabs.harvard.edu/abs/1990AJ....100..743F}
}

@ARTICLE{Reid2019ApJ,
       author = {{Reid}, M.~J. and {Menten}, K.~M. and {Brunthaler}, A. and {Zheng}, X.~W. and {Dame}, T.~M. and {Xu}, Y. and {Li}, J. and {Sakai}, N. and {Wu}, Y. and {Immer}, K. and {Zhang}, B. and {Sanna}, A. and {Moscadelli}, L. and {Rygl}, K.~L.~J. and {Bartkiewicz}, A. and {Hu}, B. and {Quiroga-Nu{\~n}ez}, L.~H. and {van Langevelde}, H.~J.},
        title = "{Trigonometric Parallaxes of High-mass Star-forming Regions: Our View of the Milky Way}",
      journal = {\apj},
         year = 2019,
        month = nov,
       volume = {885},
       number = {2},
          eid = {131},
        pages = {131},
          doi = {10.3847/1538-4357/ab4a11},
archivePrefix = {arXiv},
       eprint = {1910.03357},
 primaryClass = {astro-ph.GA},
       adsurl = {https://ui.adsabs.harvard.edu/abs/2019ApJ...885..131R}
}

@ARTICLE{turner2024,
       author = {{Turner}, Jacob E. and {Dolch}, Timothy and {Cordes}, James M. and {Ocker}, Stella K. and {Stinebring}, Daniel R. and {Chatterjee}, Shami and {McLaughlin}, Maura A. and {Catlett}, Victoria E. and {Jessup}, Cody and {Jones}, Nathaniel and {Scheithauer}, Christopher},
        title = "{A Cyclic Spectroscopy Scintillation Study of PSR B1937+21. I. Demonstration of Improved Scintillometry}",
      journal = {ApJ},
         year = 2024,
        month = sep,
       volume = {972},
       number = {1},
          eid = {16},
        pages = {16},
          doi = {10.3847/1538-4357/ad5af9},
archivePrefix = {arXiv},
       eprint = {2404.13796},
 primaryClass = {astro-ph.HE},
       adsurl = {https://ui.adsabs.harvard.edu/abs/2024ApJ...972...16T}
}

@article{Carozzi2009MNRAS,
    author = {Carozzi, T. D. and Woan, G.},
    title = {A generalized measurement equation and van Cittert-Zernike theorem for wide-field radio astronomical interferometry},
    journal = {Monthly Notices of the Royal Astronomical Society},
    volume = {395},
    number = {3},
    pages = {1558-1568},
    year = {2009},
    month = {05},
    issn = {0035-8711},
    doi = {10.1111/j.1365-2966.2009.14642.x},
    url = {https://doi.org/10.1111/j.1365-2966.2009.14642.x},
    eprint = {https://academic.oup.com/mnras/article-pdf/395/3/1558/18237690/mnras0395-1558.pdf},
}

@ARTICLE{Gupta1994MNRAS,
       author = {{Gupta}, Y. and {Rickett}, B.~J. and {Lyne}, A.~G.},
        title = "{Refractive interstellar scintillation in pulsar dynamic spectra.}",
      journal = {\mnras},
         year = 1994,
        month = aug,
       volume = {269},
        pages = {1035-1068},
          doi = {10.1093/mnras/269.4.1035},
       adsurl = {https://ui.adsabs.harvard.edu/abs/1994MNRAS.269.1035G}
}

@ARTICLE{Bhat1999ApJS,
       author = {{Bhat}, N.~D. Ramesh and {Rao}, A. Pramesh and {Gupta}, Yashwant},
        title = "{Long-Term Scintillation Studies of Pulsars. I. Observations and Basic Results}",
      journal = {\apjs},
         year = 1999,
        month = apr,
       volume = {121},
       number = {2},
        pages = {483-513},
          doi = {10.1086/313198},
archivePrefix = {arXiv},
       eprint = {astro-ph/9810354},
 primaryClass = {astro-ph},
       adsurl = {https://ui.adsabs.harvard.edu/abs/1999ApJS..121..483B}
}

@ARTICLE{Waszewski2025SpWea,
       author = {{Waszewski}, A. and {Morgan}, J.~S. and {Ekers}, R. and {Johnston-Hollitt}, M. and {Cheung}, M.~C.~M. and {Bhat}, N.~D.~R. and {Chhetri}, R. and {Fu}, S.~C.},
        title = "{Latitudinal Dependence of the Solar Wind During Periods of High and Low Activity Through Interplanetary Scintillation}",
      journal = {Space Weather},
         year = 2025,
        month = jul,
       volume = {23},
       number = {7},
          eid = {e2025SW004342},
        pages = {e2025SW004342},
          doi = {10.1029/2025SW004342},
archivePrefix = {arXiv},
       eprint = {2506.14155},
 primaryClass = {astro-ph.SR},
       adsurl = {https://ui.adsabs.harvard.edu/abs/2025SpWea..2304342W}
}

@ARTICLE{Susarla2024A&A,
       author = {{Susarla}, S.~C. and {Chalumeau}, A. and {Tiburzi}, C. and {Keane}, E.~F. and {Verbiest}, J.~P.~W. and {Hazboun}, J.~S. and {Krishnakumar}, M.~A. and {Iraci}, F. and {Shaifullah}, G.~M. and {Golden}, A. and {Bak Nielsen}, A.-S. and {Donner}, J. and {Grie{\ss}meier}, J.-M. and {Keith}, M.~J. and {Os{\l}owski}, S. and {Porayko}, N.~K. and {Serylak}, M. and {Anderson}, J.~M. and {Br{\"u}ggen}, M. and {Ciardi}, B. and {Dettmar}, R.-J. and {Hoeft}, M. and {K{\"u}nsem{\"o}ller}, J. and {Schwarz}, D. and {Vocks}, C.},
        title = "{Exploring the time variability of the solar wind using LOFAR pulsar data}",
      journal = {\aap},
         year = 2024,
        month = dec,
       volume = {692},
          eid = {A18},
        pages = {A18},
          doi = {10.1051/0004-6361/202450680},
archivePrefix = {arXiv},
       eprint = {2409.09838},
 primaryClass = {astro-ph.SR},
       adsurl = {https://ui.adsabs.harvard.edu/abs/2024A&A...692A..18S}
}

@ARTICLE{Tiburzi2023AdSpR,
       author = {{Tiburzi}, C. and {Jackson}, B.~V. and {Cota}, L. and {Shaifullah}, G.~M. and {Fallows}, R.~A. and {Tokumaru}, M. and {Zucca}, P.},
        title = "{Validation of heliospheric modeling algorithms through pulsar observations I: Interplanetary scintillation-based tomography}",
      journal = {Advances in Space Research},
         year = 2023,
        month = dec,
       volume = {72},
       number = {12},
        pages = {5287-5297},
          doi = {10.1016/j.asr.2022.04.070},
archivePrefix = {arXiv},
       eprint = {2306.07451},
 primaryClass = {astro-ph.SR},
       adsurl = {https://ui.adsabs.harvard.edu/abs/2023AdSpR..72.5287T}
}
\onecolumn

\begin{appendix}
\section{Free spectra}\label{Appendix:freespec}

Here we show the free spectrum posterior of DM variations for the three pulsars, obtained with the free-spectrum model described in Section~\ref{subsec: DM time series}.
In this model the power at each Fourier frequency is sampled independently, without imposing a power-law shape. 
For each pulsar, the spectrum is sampled at frequencies $f_i = i/T_\mathrm{span}$, up to the highest component $i = 80$ used in the analysis. 
Each violin represents the marginal posterior distribution of the RMS DM-induced timing residual at the corresponding frequency and the width of the violin is proportional to the posterior density. 
Frequencies whose posteriors extend towards the lower prior boundary are consistent with no detected power, i.e. they are effectively unconstrained, whereas the well-peaked distributions at low frequencies reflect the red-noise nature of the DM variations, with power decreasing towards higher frequencies.

\begin{figure}[h]
    \centering
    \includegraphics[width=\textwidth]{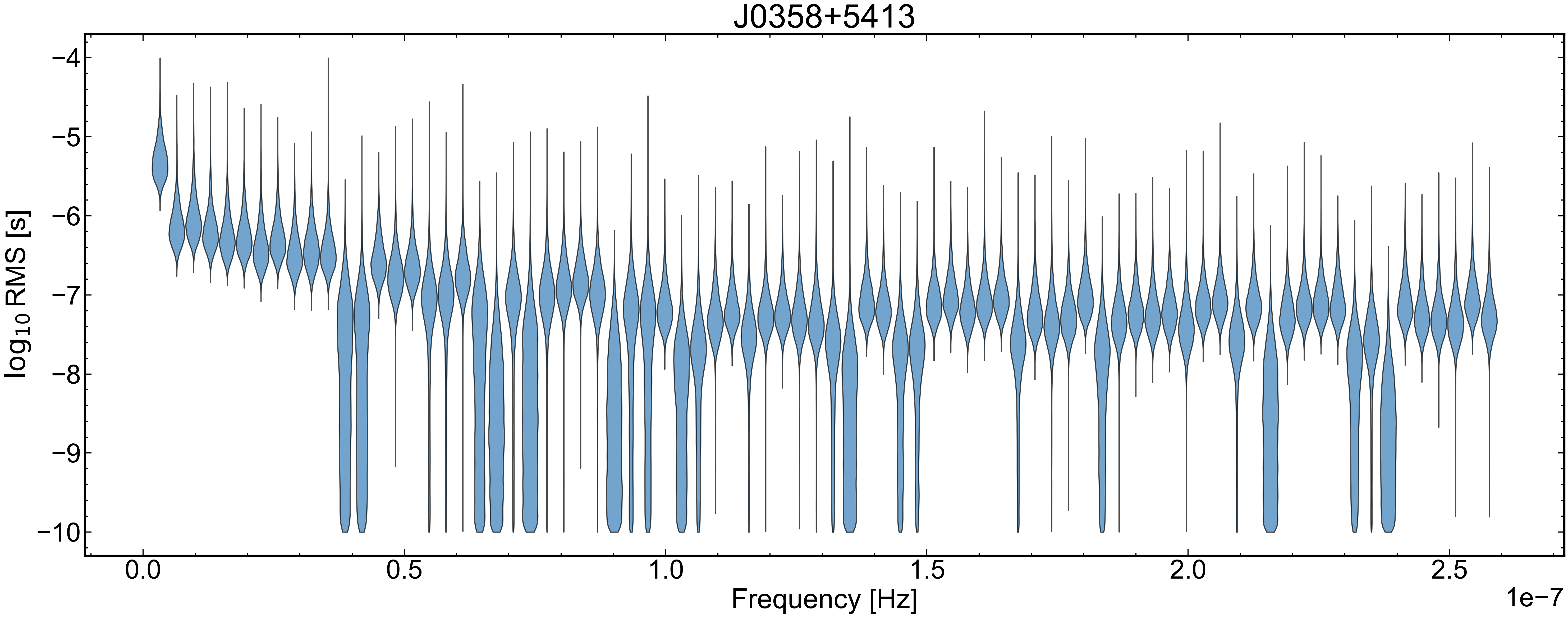}
    \caption{Free-spectrum of the DM variations for PSR~J0358+5413 computed with \textsc{Enterprise}. 
    Each violin shows the posterior distribution of power at a given Fourier frequency. 
    The amplitude is referred to a reference radio-frequency of $1.4~\mathrm{GHz}$.}
    \label{fig:freespec J0358}
\end{figure}

\begin{figure}[h]
    \centering
    \includegraphics[width=\textwidth]{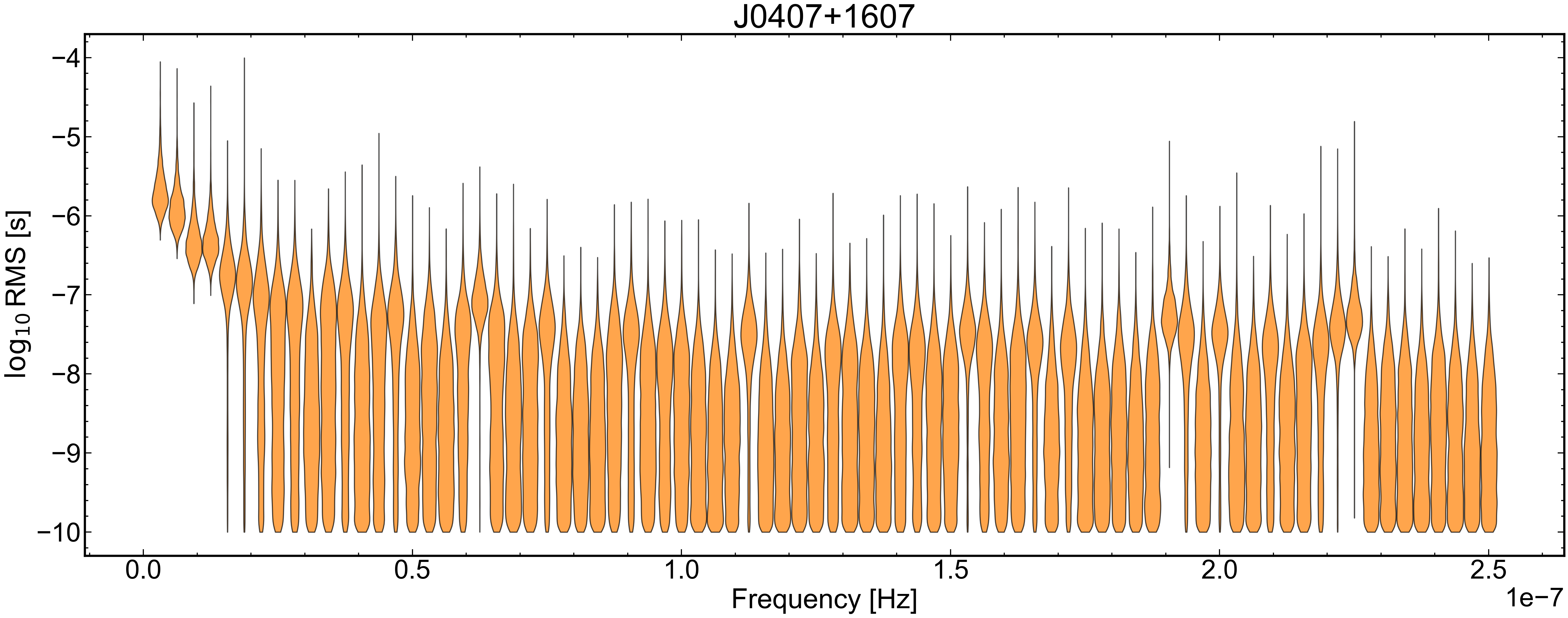}
    \caption{Same as Figure~\ref{fig:freespec J0358} for PSR~J0407+1607}
    \label{fig:freespec J0407}
\end{figure}

\begin{figure}[h]
    \centering
    \includegraphics[width=\textwidth]{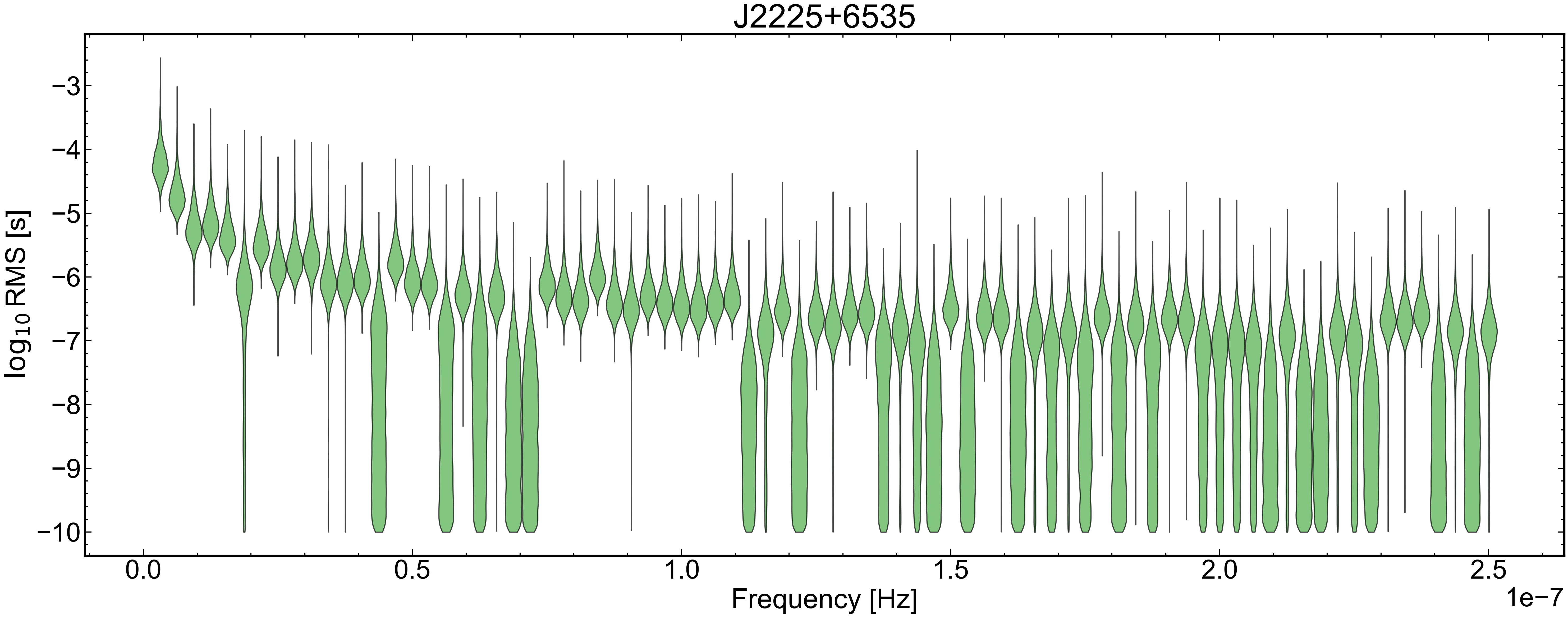}
    \caption{Same as Figure~\ref{fig:freespec J0358} for PSR~J2225+6535}
    \label{fig:placeholder}
\end{figure}

\newpage

\section{Control samples} \label{Appendix:control_samples}
\begin{figure}[h]
    \centering
    \includegraphics[width=.9\textwidth]{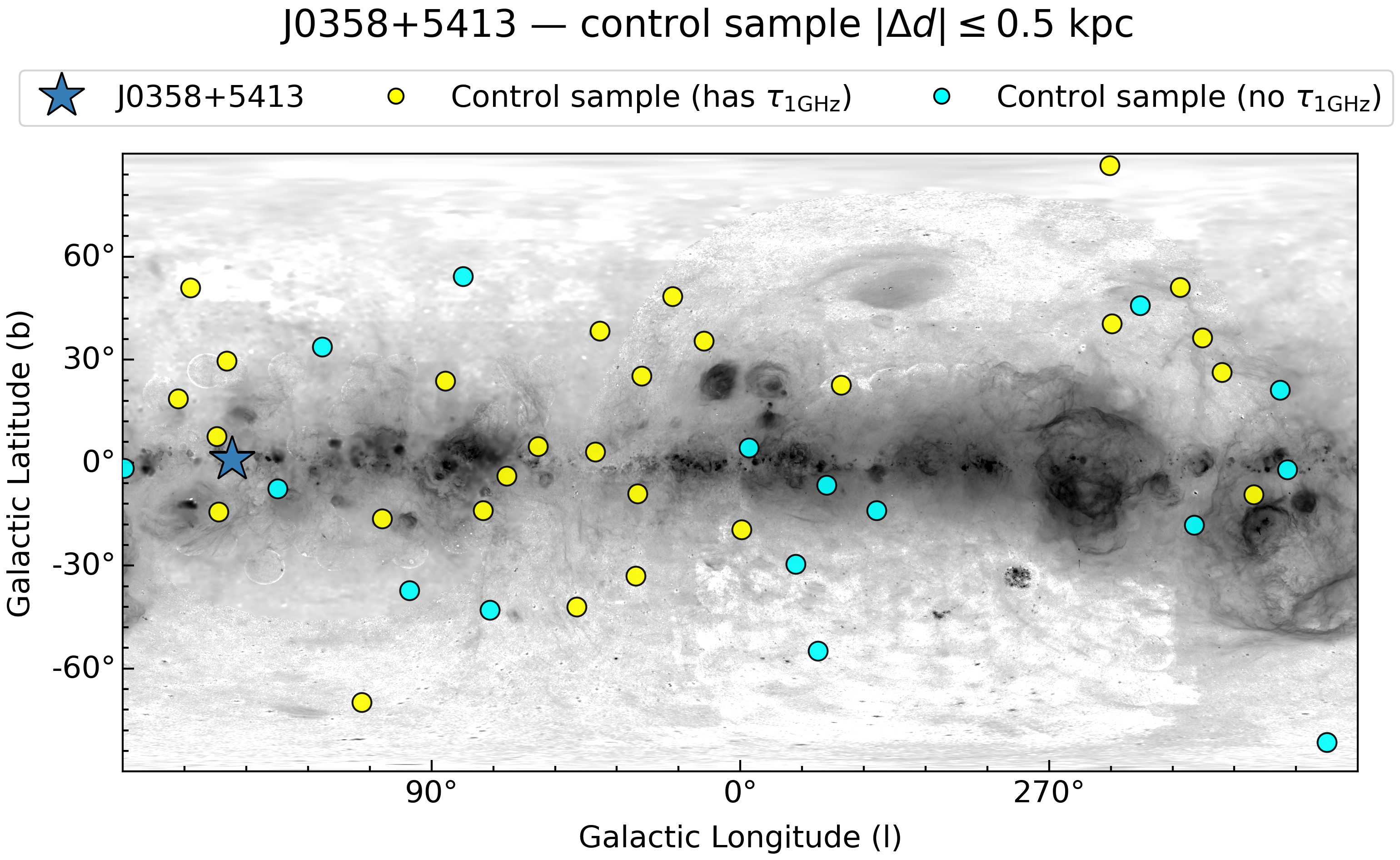}
    \caption{Galactic-coordinate distribution $(l,b)$ of the control sample for PSR~J0358+5413, built from pulsars whose distance differs from that of the target by less than $0.5~\mathrm{kpc}$. 
    Yellow circles mark control pulsars with a measured scattering timescale $\tau_{1\mathrm{GHz}}$, which enter the $\hat{C}_n^2$ estimate; cyan circles mark pulsars in the same distance range without such a measurement, shown for completeness but not used in the analysis. 
    The star marks the target pulsar PSR~J0358+5413. 
    The background shows the H$\alpha$ map of \citet{Finkbeiner2003ApJ}.}
    \label{fig:05kpcJ0358}
\end{figure}

\begin{figure}[h]
    \centering
    \includegraphics[width=.9\textwidth]{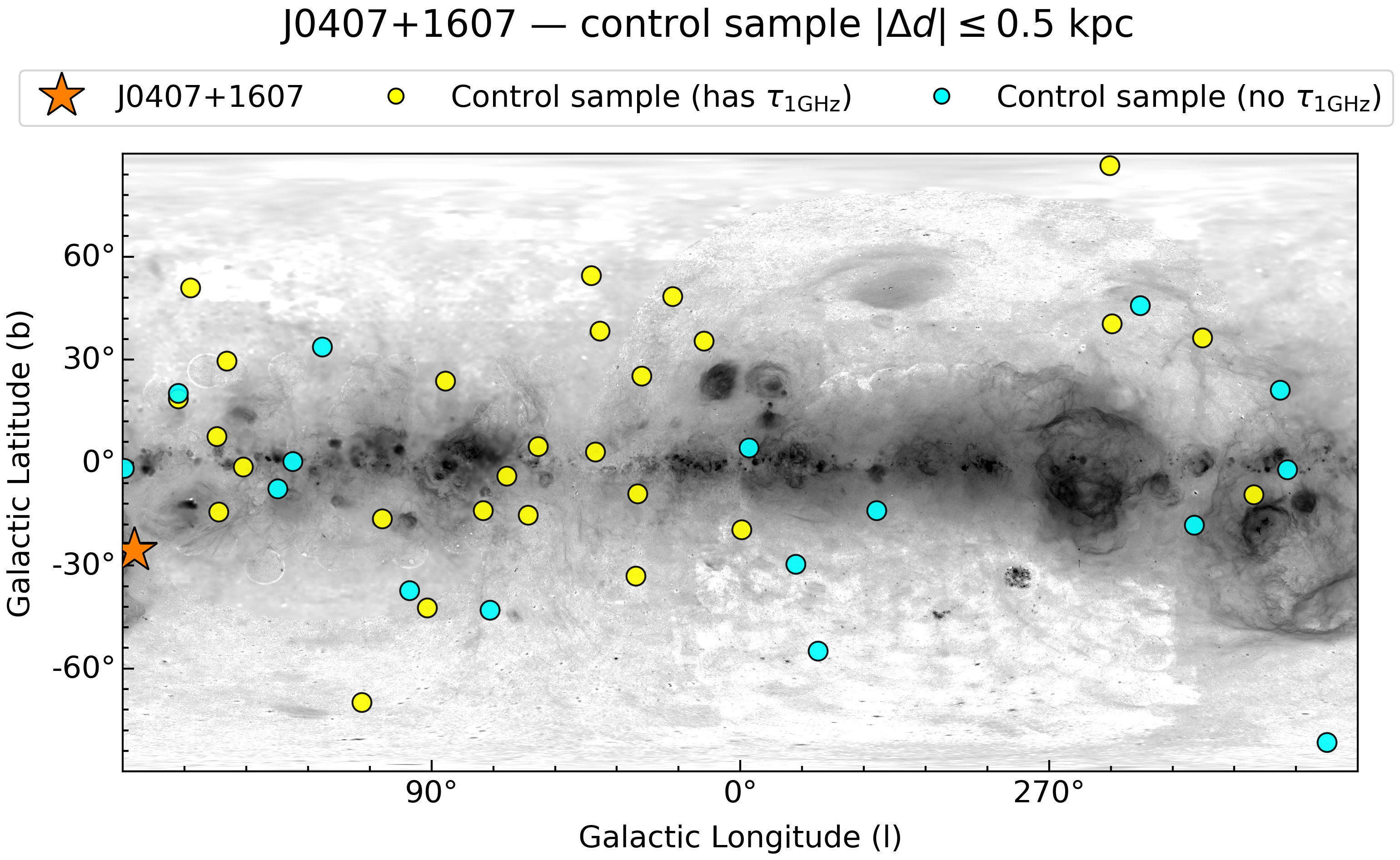}
    \caption{Same as Figure~\ref{fig:05kpcJ0358} but for PSR~J0407+1607.}
    \label{fig:05kpcJ0407}
\end{figure}

\begin{figure}[h]
    \centering
    \includegraphics[width=.9\textwidth]{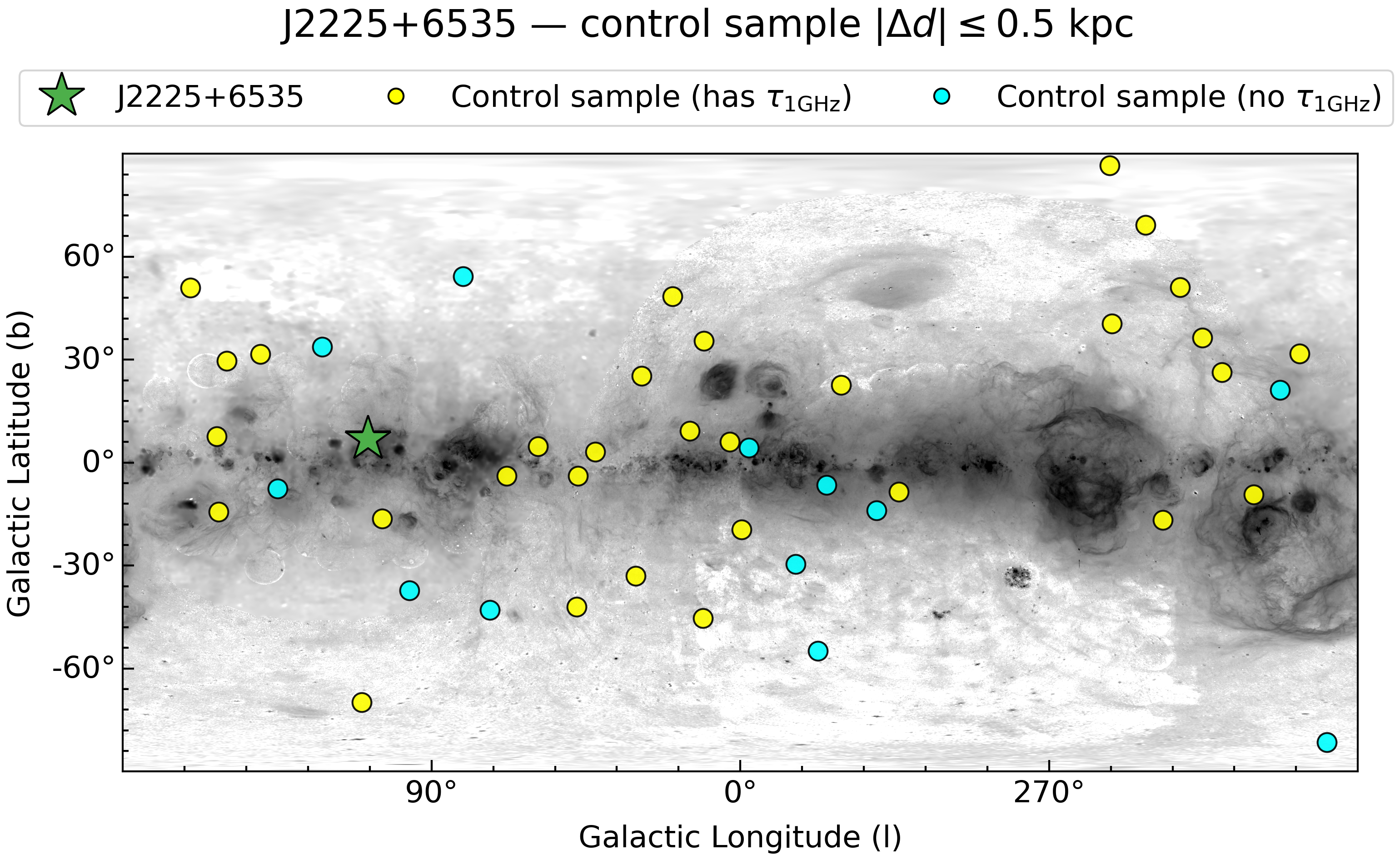}
    \caption{Same as Figure~\ref{fig:05kpcJ0358} but for PSR~J2225+6535.}
    \label{fig:05kpcJ2225}
\end{figure}

For each target pulsar we construct a control sample of pulsars along lines of sight without a known intervening HII region, used in Section~\ref{subsec:control sample} to assess whether the electron-density fluctuations towards our targets are enhanced. 
To make the comparison as fair as possible, the control sample for each pulsar is restricted to sources at a similar distance, retaining only pulsars whose distance differs from that of the target by less than $0.5~\mathrm{kpc}$. 
Figures~\ref{fig:05kpcJ0358}--\ref{fig:05kpcJ2225} show the Galactic distribution of the three control samples, distinguishing pulsars with and without a measured scattering timescale at $1~\mathrm{GHz}$.

\end{appendix}

\end{document}